\documentclass[11pt,reqno]{amsart}
\usepackage[top=2.5cm,bottom=2.5cm,left=3cm,right=3cm]{geometry}
\usepackage[T1]{fontenc}
\usepackage{lmodern}
\usepackage{amsmath,amssymb,amsthm,mathtools, enumerate,mathrsfs}
\usepackage{microtype}
\usepackage[colorlinks=true,linkcolor=blue,citecolor=blue,urlcolor=blue]{hyperref}
\allowdisplaybreaks[2]
\numberwithin{equation}{section}
\newtheorem{theorem}{Theorem}[section]
\newtheorem{proposition}[theorem]{Proposition}
\newtheorem{lemma}[theorem]{Lemma}

\theoremstyle{definition}

\theoremstyle{remark}
\newtheorem{remark}[theorem]{Remark}
\DeclareMathOperator{\Tr}{Tr}

\newcommand{\R}{\mathbb R}
\newcommand{\s}{\mathcal S}
\newcommand{\norm}[2]{\left\lVert#1\right\rVert_{#2}}

\newcommand{\cB}{\mathcal{B}}
\newcommand{\cR}{\mathcal{R}}
\title[Quantum sharp Young inequality]{Quantum sharp Young inequality}

\author{Hongsen Qiu}
\address{Institute for Advanced Study in Mathematics, Harbin Institute of Technology, Harbin, 150001, CHINA}
\email{chieughongsen@gmail.com}

\author{Xiao Xiong}
\address{Institute for Advanced Study in Mathematics, Harbin Institute of Technology, Harbin, 150001, CHINA}
\email{xxiong@hit.edu.cn}

\begin{document}
\begin{abstract}
For independent input states \(\rho,\sigma\) in a Gaussian quantum system, let $\cB_\eta(\rho,\sigma)$ denote the output of a beam-splitter, and let
\ \[
M=\sup_{\|\rho \|_{\mathcal S_p}=\|\sigma\|_{\mathcal S_q}=1} \|\cB_\eta(\rho,\sigma)\|_{\mathcal S_r}.
\]
For $1\leq p,q,r\leq \infty$ with
$1/p+1/q=1+1/r$, we decide the value of $M$ by finding the local maximizers of $M$ given by the thermal states. This solves a longstanding conjecture in quantum physics.
\end{abstract}
\maketitle

\section{Introduction}

In 1975, Beckner \cite{Beckner} proved sharp Young inequality
\[
 \|f*g\|_{L^r(\mathbb R^d)}
 \le
 \left(\frac{C_pC_q}{C_r}\right)^{d/2}
 \|f\|_{L^p(\mathbb R^d)}\|g\|_{L^q(\mathbb R^d)},
\]
where $1\leq p,q,r\leq \infty$ with
$1/p+1/q=1+1/r$ and 
\[C_p=\frac{p^{1/p}}{(p')^{1/p'}}.\]
In 1976,
Brascamp and Lieb \cite{BrascampLieb} obtained the same result through a different method. Indeed, they proved a more general form which is the celebrated Brascamp--Lieb inequality. Both work pointed out that equality is achieved by suitable Gaussian functions. In 1990, Lieb \cite{Lieb1990Gaussian} proved that Gaussian kernels have only Gaussian maximizers, which also gave a proof of
sharp Young inequality and determined the only possible maximizers.

Later, the sharp Young inequality was found has deep relations with other fields and proofs from different point of view appeared. Barthe \cite{Barthe1998ReverseBL,Barthe1998Young} discussed the relations with optimal transport and gave a simple proof through that. Another different proof comes from the heat equation. Carlen, Lieb and
Loss \cite{CarlenLiebLoss2004} first introduced a nonlinear heat flow in
their study of a sharp analogue of Young's inequality on the sphere. Then, Bennett,
Carbery, Christ and Tao \cite{BCCT2008} used the heat flow to systematically  study the Brascamp--Lieb constant and its Gaussian extremizers.

Let us mention the flow method by Bennett and
Bez \cite{BennettBez2009} (see also Toscani \cite{Toscani2014}) for convolution, where the authors use the monotonicity of a heat flow to give a direct proof of the sharp Young
inequality. Let $H_t$ denote the heat semigroup, and set
\[
 f_t=\bigl( H_{t/(pp')}(f^p)\bigr)^{1/p},
 \qquad
 g_t=\bigl( H_{t/(qq')}(g^q)\bigr)^{1/q}.
\]
One can prove that $\|f_t*g_t\|_r$ is nondecreasing in $t$. The two endpoint limits give
\begin{equation}\label{flow-BB}
 \lim_{t\to\infty}\|f_t*g_t\|_r
 =
 \|f*g\|_r,\qquad \lim_{t\to\infty}\|f_t*g_t\|_r
 =
 \left(\frac{C_pC_q}{C_r}\right)^{d/2}
 \|f\|_p\|g\|_q.
\end{equation}
The sharp Young inequality follows by comparing the two ends of
this flow.

\medskip

One of the most important connections of sharp Young inequality is with information theory. Lieb \cite{Lieb1978Wehrl} used the endpoint limit behavior of
the sharp Young inequality to obtain classical entropy power
inequality---for independent random vectors \(X\) and \(Y\) in \(\mathbb{R}^d\), denoting is differential entropy as $h(X)$ and $h(Y)$,
\[
  \exp\!\left(\frac{2h(X+Y)}{d}\right)
  \ge
  \exp\!\left(\frac{2h(X)}{d}\right)
  +
  \exp\!\left(\frac{2h(Y)}{d}\right).
\]
A systematic survey on the results of sharp Young inequality in information theory was given by Dembo, Cover and Thomas \cite{DCT1991} in 1991. Moreover, 
Carlen--Cordero \cite{CarlenCordero2009} proved that
Brascamp--Lieb inequalities are dual to subadditivity inequalities
for entropy, and Cordero--Ledoux \cite{CorderoLedoux2010} used
this duality to derive the sharp Young and entropy power inequalities. 


\medskip
 Such framework has a quantum counterpart. Let \(\hat{a}_j\) and \(\hat{b}_j\) denote the annihilation operators for the \(j\)-th
mode of two input systems. The beam-splitter 
unitary \(U_\eta\) with
transmissivity $0\leq \eta \leq 1$ acts on them by
\[
  U_\eta^\dagger \hat{a}_j U_\eta
    = \sqrt{\eta}\,\hat{a}_j+\sqrt{1-\eta}\,\hat{b}_j,
  \qquad
  U_\eta^\dagger \hat{b}_j U_\eta
    = -\sqrt{1-\eta}\,\hat{a}_j+\sqrt{\eta}\,\hat{b}_j.
\]
For independent input states \(\rho,\sigma\), applying \(U_\eta\) and tracing out the second tensor factor gives
\begin{equation*}
  \cB_\eta(\rho,\sigma)
     =\operatorname{Tr}_2\!\left[U_\eta(\rho\otimes\sigma)U_\eta^\dagger\right].
\end{equation*}
The characteristic function of $\cB_\eta(\rho,\sigma)$ is given as 
\[ \chi_\rho(\sqrt\eta\,\xi)
 \chi_\sigma(\sqrt{1-\eta}\,\xi),\] which is the same product rule as for the characteristic function of the linear combination of two independent random variables.
Hence, the beam-splitter is viewed as the quantum convolution, e.g, see
\cite{BeigiM}. Another way to understand the beam-splitter as quantum convolution is to view the Gaussian quantum system as twisted group von Neumann algebra, and then identify the quantum convolution as the predual of comultiplication between the corresponding von Neumann algebras
\cite[Sections~5]{QX}.

Under this point of view, K\"onig and Smith \cite{KonigSmith2014}
proved  the quantum entropy power inequality at
$\eta=1/2$. De Palma, Mari and Giovannetti
\cite{DePalmaMariGiovannetti2014} proved the entropy power inequality
for every $0<\eta<1$. For independent
$n$-mode input states $\rho,\sigma$, it reads
\[
 \exp\!\left(\frac{S(\cB_\eta(\rho,\sigma))}{n}\right)
 \ge
 \eta\exp\!\left(\frac{S(\rho)}{n}\right)
 +(1-\eta)\exp\!\left(\frac{S(\sigma)}{n}\right),
 \qquad S(\rho)=-\operatorname{Tr}(\rho\log\rho).
\]
De Palma and Trevisan \cite{DePalmaTrevisan2018} adapted the heat flow method to prove the
conditional form when the inputs are conditionally independent
given a quantum memory. On the Brascamp--Lieb side, Berta, Sutter
and Walter \cite{BertaSutterWalter2023} established a duality
between quantum entropy inequalities and quantum Young-type inequalities.

All these results naturally ask for a quantum counterpart of the sharp Young inequality. De Palma, Trevisan,
Giovannetti and Ambrosio \cite[Conjecture~V.16]{depalma-survey}
conjectured that
 \[
M=\sup_{\|\rho \|_p=\|\sigma\|_q=1} \|\cB_\eta(\rho,\sigma)\|_{\mathcal S_r}
\]
 is sill saturated by Gaussian states. In a recent work \cite{QX}, we proved the sharp Hausdorff--Young inequality for the Weyl transform, which yields the partial result  for $1\le p,q\le2\le r\le\infty$, just as Beckner did in \cite{Beckner}. In this paper, we are going to give a full solution of the quantum sharp Young inequality.

\begin{theorem}\label{thm:beam-main}
Let $1<p,q<\infty$, $1<r\le\infty$, and
$1/p+1/q=1+1/r$. 
Then
\begin{equation}\label{eq:sharp-beam}
 \norm{\cB_\eta(X,Y)}r
 \le \left[\eta^{-1/p'}(1-\eta)^{-1/q'}\frac{C_pC_q}{C_r}\right]^m
     \norm Xp\norm Yq.
\end{equation}
The constant is sharp.
\end{theorem}

\medskip
\noindent {\bf Proof strategy.}
By the nonsharp Young inequality (Lemma \ref{lem:ordinary-young} below), $M$ is a finite positive number. In order to prove the sharp Young inequality, it suffices to find one (pair of) maximizer for $\|\cB_\eta(x,y)\|_r$. However, 
as \cite{depalma-survey} conjectured,  the sharp constant might be saturated
from thermal Gaussian inputs in the infinite-temperature
limit. Thus we can not assume the existence of global maximizer a priori.

The main conceptual point of our proof for the sharp Young inequality is that we instead define a regularized version of $M$. Such regularized supremum can be attained where its maximizers that can be completely identified.

For $t\geq 0$, define the heat semigroup $H_t$ by
\[
 H_t(X)
 =\frac{1}{(2\pi t)^m}
   \int_{\mathbb R^{2m}}
   e^{-|z|^2/(2t)}D(z)XD(z)^*\,dz,
 \qquad
 H_0(X)=X.
\]
It satisfies semigroup identity
$H_{t+t^\prime}=H_tH_{t^\prime}$.
Each $H_t$ is normal, unital, and completely positive,
and trace-preserving. 
For $X$ with characteristic function $\chi_X$, $H_t(X)$ has a equivalent definition on the characteristic function
\begin{equation*}
 \chi_{H_t(X)}(\xi)
 =e^{-t|\xi|^2/2}\chi_X(\xi).
\end{equation*}

For convenience, we always put
\begin{equation*}
 (a_1,a_2,a_3)=(p,q,r),\qquad (\lambda_1,\lambda_2,\lambda_3)=\left(\frac1{p'},\frac1{q'},\frac1r\right),\qquad
 (w_1,w_2,w_3)=(\eta,1-\eta,1).
\end{equation*}
Fix $t>0$ and put $\Phi_t(X,Y)=H_t \mathcal{B}_\eta(X,Y)$. Denote
\[
M_{t}
 =
 \sup_{\|X\|_p=\|Y\|_q=1}
 \|\Phi_{t}(X,Y)\|_r .
\]
This supremum can be seen as a regularized version of $M$, which is the quantum counterpart of $\|f_t*g_t\|_r$ in \eqref{flow-BB}. By the nonsharp Young inequality, $M_{t}$ is finite.
For $i=1,2,3$, put
\begin{equation}\label{eq:thermal-parameters}
 \begin{gathered}
 u_i=\frac{2s w_i}{\lambda_i},\qquad
 B_i=\sum_{j\ne i}w_j\coth(u_j/2)+2t,\qquad
 v_i=\log\frac{B_i+w_i}{B_i-w_i},\\
 \gamma_i=\frac{u_i+v_i}{a_i},\qquad
 \beta_i=\lambda_i u_i-(1-\lambda_i)v_i.
 \end{gathered}
\end{equation}
We will explain in Section \ref{sec:regularization} the choice of the parameters \eqref{eq:thermal-parameters}.
With $S_i=e^{-\beta_i\hat{N}/2}$ (here $\hat{N}=\sum_{j=1}^m \hat{a}_j^{\dagger}\hat{a}_j$ denotes the number operator), put
\begin{equation*}
 \Phi_{t,s}(X,Y)=S_3\Phi_t(S_1XS_1,S_2YS_2)S_3 .
\end{equation*}
Write $M_{t,s}$ for the supremum of the output $\s_r$-norms over positive inputs of $\s_p$ and $\s_q$-norm one:
\[
 M_{t,s}
 =
 \sup_{\|X\|_p=\|Y\|_q=1}
 \|\Phi_{t,s}(X,Y)\|_r .
\]
This supremum can be seen as a regularized localized version of $M$. Again by the nonsharp Young inequality, $M_{t,s}$ is finite.

The following two advantages of $M_{t,s}$ over $M$ are crucial to obtain the sharp Young constant:
\begin{enumerate}[$\rm (A)$]
\item \label{existence} the maximaizer of $M_{t,s}$ exists;
\item \label{thermal} every positive maximizer pair of $M_{t,s}$ is a thermal pair.
\end{enumerate}
We will show \eqref{existence} in Section \ref{sec:regularization}, and show \eqref{thermal} in Section \ref{sec:maximizer-eq}. We will also prove in Section \ref{sec:regularization} that
\[
\lim_{t\to 0^+}\,\lim_{s\to 0^+}M_{t,s}=M.
\]
Put all the above ingredients together, we finally conclude the sharp Young inequality, see Section \ref{sec:sharp-constant}.

\medskip

\noindent{\bf AI Statement.}
The proof strategy appeared much ealier than the annoucement of this manuscript, but the authors gave up to continuing the computation in Section \ref{sec:thermal-max}. In September, 2026, OpenAI claimed a proof of the entropy photon-number inequality~\cite{EPNI}. After analyzing that proof with GPT-6-Astra, the authors realized it shares highly similar philosophy with theirs. That result highly encourages the authors to go back and finish this manuscript. 

The authors acknowledge the use of GPT-6-Astra for Tex editing and useful advice in the computation in Section \ref{sec:thermal-max}. The authors checked all results and take full responsibility of this manuscript.

\section{Preliminaries}\label{sec:main}
In this paper, we always consider a separable Hilbert space $\mathcal{H}$. Denote all bounded linear operators on $\mathcal{H}$ by $\mathcal{B(H)}$, equipped with the operator trace $\Tr$. Also denote the identity operator by $I$. For \(1\le p<\infty\), the Schatten-$p$  is defined by
\[\mathcal S_p(\mathcal H):=\left\{X\in\mathcal B(\mathcal H)\,:\,\Tr(|X|^p)<\infty\right\}\]
The Schatten-$p$ norm is
\[
  \|T\|_{\mathcal S_p}=\bigl(\Tr(|T|^p)\bigr)^{1/p}.
\]
For \(p=\infty\), set
\(\mathcal S_\infty(\mathcal H)=\mathcal B(\mathcal H)\) and write
\(\|T\|_{\mathcal S_\infty}\) for the operator norm. We may simply write $\|\cdot\|_p=\|\cdot\|_{\mathcal S_p}$. 

\subsection{Gaussian quantum systems}
An $m$-mode Gaussian quantum system is described on the Hilbert space
$\mathcal H=L_2(\mathbb R^m)$. For $x\in\mathbb R^m$, the position and
momentum operators are
\[
 \hat{Q}_j u(x)=x_j u(x),
 \qquad
 \hat{P}_j u(x)=-i\partial_j u(x),
 \qquad j=1,\ldots,m.
\]
These operators are initially defined on $\mathcal S(\mathbb R^m)$. Put
\[
 \hat{R}=(\hat{Q}_1,\hat{P}_1,\ldots,\hat{Q}_m,\hat{P}_m),
 \qquad
 J=\bigoplus_{j=1}^m
 \begin{pmatrix}
  0&1\\
  -1&0
 \end{pmatrix}.
\]
The canonical commutation relations take the form
\[
 [\hat{R}_j,\hat{R}_k]=iJ_{jk}I.
\]

A quantum state is a positive operator $\rho \in \s_1(\mathcal{H})$ with
$\Tr\rho=1$. For $\xi\in\mathbb R^{2m}$, the Weyl
displacement operator is defined by
\[
 D(\xi)=e^{i\xi\hat{R}}.
\]
They satisfy 
\[
 D(\xi)D(\zeta)
 =
 e^{-\frac{i}{2}\xi\cdot J\zeta}D(\xi+\zeta),
 \qquad
 D(\xi)^*=D(-\xi).
\]
For $X\in \s_1(\mathcal{H})$, its characteristic function is
\[
 \chi_X(\xi)=\operatorname{Tr}\bigl(XD(\xi)\bigr).
\]

A state $\rho$ is Gaussian if its characteristic function has the form
\[
 \chi_\rho(\xi)
 =
 \exp\!\left(
  i\xi\cdot z-\frac12\xi\cdot V\xi
 \right).
\]
Here $z$ is the vector of first moments and $V$ is the covariance matrix:
\[
 z_j=\operatorname{Tr}(\rho \hat{R}_j),
 \qquad
 V_{jk}
 =
 \frac12\operatorname{Tr}
 \bigl(\rho\{\hat{R}_j-z_jI,\hat{R}_k-z_kI\}\bigr),
 \qquad
 \{A,B\}=AB+BA.
\]
A real vector $z$ and a real symmetric matrix $V$ determine a Gaussian
state precisely when
\[
 V+\frac{i}{2}J\geq0.
\]
The state is centered if $z=0$. With the convention above, the vacuum
has covariance $I_{2m}/2$.

The annihilation, creation and number operators are
\[
 \hat{a}_j=\frac{\hat{Q}_j+i\hat{P}_j}{\sqrt2},
 \qquad
 \hat{a}_j^{\dagger}=\frac{\hat{Q}_j-i\hat{P}_j}{\sqrt2},
 \qquad
 \hat{N}=\sum_{j=1}^m \hat{a}_j^{\dagger}\hat{a}_j.
\]
For $\beta>0$, the \emph{thermal state} at inverse temperature $\beta$ is
\[
 \rho_\beta
 =
 \frac{e^{-\beta \hat{N}}}{\operatorname{Tr}(e^{-\beta \hat{N}})}
 =
 (1-e^{-\beta})^m e^{-\beta \hat{N}}.
\]
It is a centered Gaussian state with covariance matrix
\(
 \frac12\coth\!\left(\frac{\beta}{2}\right)I_{2m}
\). In this paper, we will deal with the Schatten-$p$ norm and may often face the normalization issues. For the convienience, we call a operator propotional to some $e^{-\beta \hat{N}}$ \emph{thermal}.

Write
\(\hat R_i^{(1)}=\hat R_i\otimes I\) and
\(\hat R_i^{(2)}=I\otimes\hat R_i\).
For \(0<\eta<1\), the beam-splitter unitary \(U_\eta\) with transmissivity
\(\eta\) acts by
\[
 U_\eta^*
 \begin{pmatrix}\hat R_i^{(1)}\\ \hat R_i^{(2)}\end{pmatrix}
 U_\eta
 =
 \begin{pmatrix}
 \sqrt{\eta} & \sqrt{1-\eta}\\
 -\sqrt{1-\eta} & \sqrt{\eta}
 \end{pmatrix}
 \begin{pmatrix}\hat R_i^{(1)}\\ \hat R_i^{(2)}\end{pmatrix},
 \qquad i=1,\ldots,2m.
\]
For \(X,Y\in\s_1(\mathcal H)\), define
\[
 \cB_\eta(X,Y)
 =\operatorname{Tr}_2\!\left[U_\eta(X\otimes Y)U_\eta^*\right],
\]
where \(\operatorname{Tr}_2\) is the partial trace over the second
tensor factor.
The action of the beam splitter on the Weyl displacement operators gives
\[
 U_\eta^*(D(\xi)\otimes I)U_\eta
 =
 D(\sqrt\eta\,\xi)\otimes
 D(\sqrt{1-\eta}\,\xi).
\]
Consequently,
\begin{equation}\label{eq:beam-characteristic}
 \chi_{\cB_\eta(X,Y)}(\xi)
 =
 \chi_X(\sqrt\eta\,\xi)
 \chi_Y(\sqrt{1-\eta}\,\xi).
\end{equation}

For a completely positive map $\Phi$, the
positive block-matrix argument gives
\begin{equation}\label{eq:positive-reduction}
 \|\Phi(X\otimes Y)\|_r
 \le
 \max\{\|\Phi(|X|\otimes|Y|)\|_r,
          \|\Phi(|X^*|\otimes|Y^*|)\|_r\}.
\end{equation}
Indeed, for $T=X\otimes Y$, complete positivity gives
\[
 \begin{pmatrix}\Phi(|T^*|)&\Phi(T)\\
                 \Phi(T)^*&\Phi(|T|)\end{pmatrix}\ge0 .
\]
Hence $\Phi(T)=\Phi(|T^*|)^{1/2}C\Phi(|T|)^{1/2}$ for a contraction
$C$, and $\|\Phi(T)\|_r^2\le\|\Phi(|T^*|)\|_r\,\|\Phi(|T|)\|_r$.

By \eqref{eq:positive-reduction}, the optimal constant in
\eqref{eq:sharp-beam} is
\begin{equation}\label{eq:positive-supremum}
 M=\sup_{\substack{A_1,A_2\ge0\\ \|A_1\|_p=\|A_2\|_q=1}}
                  \|B_\eta(A_1,A_2)\|_r<\infty .
\end{equation}
Hence, we make the convention that all the discussion below are restricted on positive input operators.

\subsection{Non-sharp Young inequality}
We first prove the non-sharp Young inequality through a standard complex interpolation argument.
\begin{lemma}\label{lem:ordinary-young}
For $0<\eta<1$ and $X\in \s_p, Y\in \s_q$, the following inequality holds:
\begin{equation*}
 \norm{\cB_\eta(X,Y)}r
 \le\eta^{-m/p'}(1-\eta)^{-m/q'}\norm Xp\norm Yq,
 \qquad\frac1p+\frac1q=1+\frac1r.
\end{equation*}
\end{lemma}

\begin{proof}
 We first prove that,
for every $1\leq s\leq\infty$,
\begin{equation}\label{eq:young-one-sided}
 \norm{\cB_\eta(X,Y)}s
 \leq
 (1-\eta)^{-m/s'}\norm X1\norm Ys.
\end{equation}
For $s=1$, the map
\[
 T\longmapsto \operatorname{Tr}_2(U_\eta T U_\eta^*)
\]
is completely positive and trace preserving. Hence
\[
 \norm{\cB_\eta(X,Y)}1
 \leq\norm{X\otimes Y}1
 =\norm X1\norm Y1.
\]
For $s=2$, Plancherel's identity for Weyl characteristic functions gives
\begin{align*}
 \norm{\cB_\eta(X,Y)}2^2
 &=(2\pi)^{-m}\int_{\R^{2m}}
   |\chi_X(\sqrt\eta\,\xi)|^2
   |\chi_Y(\sqrt{1-\eta}\,\xi)|^2\,d\xi\\
 &\leq
 \norm X1^2(2\pi)^{-m}\int_{\R^{2m}}
   |\chi_Y(\sqrt{1-\eta}\,\xi)|^2\,d\xi\\
 &=(1-\eta)^{-m}\norm X1^2\norm Y2^2,
\end{align*}
where we used $|\chi_X(\xi)|\leq\norm X1$. Thus
\[
 \norm{\cB_\eta(X,Y)}2
 \leq(1-\eta)^{-m/2}\norm X1\norm Y2.
\]

The definition of the beam-splitter gives
\[
 \cB_\eta(X,I)=(1-\eta)^{-m}(\operatorname{Tr}X)I
 \qquad (X\geq0).
\]
If $X\in\s_1$ and $Y\in\s_\infty$, we have
\[\cB_\eta(X,Y)\leq \|Y\|_\infty \cB_\eta(X,I)\]
and then
\[
 \norm{\cB_\eta(X,Y)}\infty
 \leq(1-\eta)^{-m}\norm X1\norm Y\infty.
\]
Interpolation between the cases $s=1,2,\infty$ proves
\eqref{eq:young-one-sided}.

Interchanging the two inputs in
\eqref{eq:beam-characteristic} gives
\[
 \cB_\eta(X,Y)=\cB_{1-\eta}(Y,X).
\]
Consequently,
\begin{equation}\label{eq:young-one-sided-reversed}
 \norm{\cB_\eta(X,Y)}s
 \leq
 \eta^{-m/s'}\norm Xs\norm Y1.
\end{equation}
One more interpolation between
\[
\|\cB_\eta(X,Y)\|_r
\leq(1-\eta)^{-m/r'}\|X\|_1\|Y\|_r
,\qquad
\|\cB_\eta(X,Y)\|_r
\leq\eta^{-m/r'}\|X\|_r\|Y\|_1
\]
gives
\[
\|\cB_\eta(X,Y)\|_r
\leq
\bigl((1-\eta)^{-m/r'}\bigr)^{1-\theta}
\bigl(\eta^{-m/r'}\bigr)^\theta
\|X\|_p\|Y\|_q.
\]
This completes the proof.
\end{proof}

For a completely positive map $\Phi$ and $T=X\otimes Y$,
\[
 \begin{pmatrix}\Phi(|T^*|)&\Phi(T)\\
                 \Phi(T)^*&\Phi(|T|)\end{pmatrix}\ge0 .
\]
Hence $\Phi(T)=\Phi(|T^*|)^{1/2}C\Phi(|T|)^{1/2}$ for a contraction
$C$, and $\|\Phi(T)\|_r^2\le\|\Phi(|T^*|)\|_r\,\|\Phi(|T|)\|_r$. This yields
\[
 \|\Phi(X\otimes Y)\|_r
 \le
 \max\{\|\Phi(|X|\otimes|Y|)\|_r,
          \|\Phi(|X^*|\otimes|Y^*|)\|_r\}.
\]
Hence the optimal constant in
\eqref{eq:sharp-beam} is
\begin{equation}\label{eq:positive-supremum}
 M=\sup_{\substack{A_1,A_2\ge0\\ \|A_1\|_p=\|A_2\|_q=1}}
                  \|B_\eta(A_1,A_2)\|_r<\infty .
\end{equation}
We make the convention that all the discussion below are restricted on positive input operators.

\section{Existence of regularized maximizers}\label{sec:regularization}
In this section, we are goint to explore the necessary conditions that a maximizing input pairs must satisfy. For a fixed positive pair $A_1,A_2$ with nonzero output, set
\[
 A_3=\frac{\Phi_{t,s}(A_1,A_2)}{\|\Phi_{t,s}(A_1,A_2)\|_r}.
\]
For self-adjoint $X$, once $A_1,A_2$ fixed, define $\cR_1,\cR_2$ by the Riesz representation:
\[
\begin{aligned}
 \left.\frac{d}{d\varepsilon}\right|_{\varepsilon=0}\|\Phi_{t,s}(A_1+\varepsilon X,A_2)\|_r
 &=\Tr\!\left[A_3^{r-1}\Phi_{t,s}(X,A_2)\right]
 =\Tr(\cR_1X),\\
 \left.\frac{d}{d\varepsilon}\right|_{\varepsilon=0}\|\Phi_{t,s}(A_1,A_2+\varepsilon X)\|_r
 &=\Tr\!\left[A_3^{r-1}\Phi_{t,s}(A_1,X)\right]
 =\Tr(\cR_2X).
\end{aligned}
\]
These are positive operators in $\s_{p'}$ and $\s_{q'}$ by positivity
of $\Phi_{t,s}$ and Schatten duality. These definitions give
$$ \Tr(\mathcal R_i A_i)= \|\Phi_{t,s}(A_1,A_2)\|_r,\qquad i=1,2.$$

\begin{proposition}\label{prop:regularized-maximizer}
Their exists $A_1\in \s_p(\mathcal{H})$, $A_2\in \s_q(\mathcal{H})$ such that $\|\Phi_{t,s}(A_1,A_2)\|_r=M_{t,s}$. They satisfy:
\begin{itemize}
\item Euler equaition:\begin{equation*}
 \cR_i=\|\Phi_{t,s}(A_1,A_2)\|_r A_i^{a_i-1},\qquad i=1,2.
\end{equation*}
\item Schwartz property:\begin{equation}\label{eq:gaussian-envelope}
 0<A_i\le C_i e^{-c_i\hat{N}},\qquad i=1,2,3.
\end{equation}
\end{itemize}
Moreover,
\begin{equation}\label{eq:regularized-limits}
 \lim_{t\to 0^+}\lim_{s\to 0^+}M_{t,s}=M .
\end{equation}
\end{proposition}

\begin{proof}
Let $P_k=\sum_{i=0}^{k-1}|i\rangle \langle i|$ be the finite-rank projections.
For $\|A\|_{a_i}\le1$, H\"older's inequality gives
\[
 \|S_iAS_i-P_kS_iAS_iP_k\|_1
 \le 2\|S_i\|_2\,\|(I-P_k)S_i\|_2.
\]
Let $(A_1^{(n)},A_2^{(n)})_n$ be a positive normalized maximizing
sequence. By Banach-Alaoglu Theorem, we may pass to a subsequence with
$A_i^{(n)}\rightharpoonup A_i$ in $\s_{a_i}$, where $A_i\ge0$ and
$\|A_i\|_{a_i}\le1$. For fixed $k$, weak convergence gives
\[
 \bigl\|P_kS_i(A_i^{(n)}-A_i)S_iP_k\bigr\|_1
 \le\sum_{j,\ell=0}^{k-1}
    \Bigl|\Tr\Bigl(S_i|l\rangle \langle j|S_i(A_i^{(n)}-A_i)\Bigr)\Bigr|
 \longrightarrow0 .
\]
Note that
\[
\begin{aligned}
 &\|S_iA_i^{(n)}S_i-S_iA_iS_i\|_1\\
 \le& \|S_iA_i^{(n)}S_i-P_kS_iA_i^{(n)}S_iP_k\|_1+\|P_kS_i(A_i^{(n)}-A_i)S_iP_k\|_1+\|P_kS_iA_iS_iP_k-S_iA_iS_i\|_1\\
 \le& \|P_kS_i(A_i^{(n)}-A_i)S_iP_k\|_1
      +4\|S_i\|_2\,\|(I-P_k)S_i\|_2.
\end{aligned}
\]
Hence
\[
 \lim_{n\to\infty}\|S_iA_i^{(n)}S_i-S_iA_iS_i\|_1=0,
 \qquad i=1,2, 
\]
and $\s_1$ convergence implies convergence in $\s_{a_i}$. By
non-sharp Young inequality, the
outputs converge in $\s_r$. Thus
\[
 M_{t,s}
 =\lim_{n\to\infty}\|\Phi_{t,s}(A_1^{(n)},A_2^{(n)})\|_r
 =\|\Phi_{t,s}(A_1,A_2)\|_r .
\]
By homogeneity and the definition of $M_{t,s}$,
\[
 M_{t,s}
 \le M_{t,s}\|A_1\|_p\|A_2\|_q
 \le M_{t,s}.
\]
So $\|A_1\|_p=\|A_2\|_q=1$ and $(A_1,A_2)$ attains the supremum.

Now we fix a maximizing pair $(A_1,A_2)$. H\"older's inequality gives
\[
 \|\cR_1\|_{p'}
 =\sup_{\substack{T\ge0\\\|T\|_p=1}}\Tr(\cR_1T)
 \le\sup_{\substack{T\ge0\\\|T\|_p=1}}
       \Tr\left(A_3^{r-1}\Phi_{t,s}(T,A_2)\right)
 \le M_{t,s}.
\]
The same bound holds for $\|\cR_2\|_{q'}$. Thus for $i=1,2$,
\[
 \|\Phi_{t,s}(A_1,A_2)\|_r
 =\Tr(\cR_iA_i)
 \le\|\cR_i\|_{a_i'}
 \le M_{t,s}
 =\|\Phi_{t,s}(A_1,A_2)\|_r.
\]
H\"older inequality asks $ \cR_i=\|\Phi_{t,s}(A_1,A_2)\|_r A_i^{a_i-1}$.

Besides, for nonzero $T\in \mathcal{B(H)}_+$ and non-zero $f\in L_2(\R^m)$,
\[
 \langle f ,H_t(T)f\rangle
   =\int_{\R^{2m}}\|T^{1/2}D(\xi)f\|^2
     \frac{e^{-|\xi|^2/(2t)}}{(2\pi t)^m}\,d\xi>0,
\]
since \(\{D(\xi)f\}\) spans a
dense subspace \cite{Folland1989}, so $H_t(T)$ is
faithful.  Injectivity of $S_3$ further gives $\Phi_{t,s}(A_1,A_2)>0$. Given any nonzero  $P=|x\rangle\langle x|$,
\[
 \langle x,\cR_1 x\rangle=\Tr \cR_1 P=
 \Tr\!\left[A_3^{r-1}\Phi_{t,s}(P,A_2)\right]>0.
\]
The Euler equation yields $A_1>0$. Simlarly $A_2>0$.

Trace preservation and the bound $T\le(\Tr T)I$ for $T\ge0$ give
\[
 \begin{aligned}
 \Phi_{t,s}(A_1,A_2)&\le(\Tr\widetilde A_1)(\Tr\widetilde A_2)S_3^2,\\
 \Tr R_1X&\le
 \|S_3A_3^{r-1}S_3\|_\infty
       (\Tr\widetilde A_2)\Tr(S_1XS_1)\qquad(X\ge0).
 \end{aligned}
\]
Interchanging the inputs gives
\[A_i^{a_i-1}=\cR_i/\|\Phi_{t,s}(A_1,A_2)\|_r\le C_i'S_i^2,\qquad i=1,2.\]
Since $\|A_i\|_\infty\le1$, the operator-monotone
function $f(z)=z^{s_i}$ with $s_i=\min\{1,1/(a_i-1)\}$ gives
\[
 A_i\le(A_i^{a_i-1})^{s_i}
     \le(C_i')^{s_i}e^{-s_i\beta_i\hat{N}}.
\]
Together with the bound on the output, this gives
\eqref{eq:gaussian-envelope}. The normalized output $A_3$ has operator norm
at most one, so we obtain
\[
 A_3^{r-1}\le A_3^{\min\{1,r-1\}}\le C_3^{\min\{1,r-1\}} e^{-\min\{1,r-1\}\beta_3\hat{N}}.
\]

We now check the convergence of $M$. $M_{t,s}\le M_t\le M$ holds trivially. For any fixed
normalized positive pair, $S_iXS_i\to X$ in its Schatten norm as
$s\to 0^+$, and $H_t X\to X$ in $\s_r$ as
$t\to 0^+$. Thus
\[
 \|\Phi_t(A_1,A_2)\|_r\le\liminf_{s\to 0^+} M_{t,s},
 \qquad
 \|B_\eta(A_1,A_2)\|_r\le\liminf_{t\to 0^+} M_t.
\]
Taking the two suprema gives \eqref{eq:regularized-limits}.
\end{proof}

We next explain the choice of the parameters in
\eqref{eq:thermal-parameters} by constructing a pair satisfying the
Euler equations above. Take possible thermal maximizers $(A_1,A_2)$ such that
\[
 A_i=(1-e^{-a_i\gamma_i})^{m/a_i}e^{-\gamma_i\hat{N}},
 \qquad i=1,2,3.
\]
Hence 
\[
\|\Phi_{t,s}(A_1,A_2)\|_r\propto \Tr\!\left[\Phi_{t,s}(A_1,A_2)A_3^{r-1}\right]
=
\Tr\!\left[
\Phi_t(S_1A_1S_1,S_2A_2S_2)\,S_3A_3^{r-1}S_3
\right].
\]
Put
\[
 S_i A_i S_i=(1-e^{-a_i\gamma_i})^{m/a_i}e^{-u_i\hat{N}}
 \quad(i=1,2),\qquad
 S_3A_3^{r-1}S_3=(1-e^{-r\gamma_3})^{m/r'}e^{-u_3\hat{N}}.
\]
Thus $u_i=\gamma_i+\beta_i$ for $i=1,2$, and $u_3=(r-1)\gamma_3+\beta_3$.

We first consider the Euler equation for \(A_1\). For any $X\in \mathcal{B(H)}$, traciality gives
\[
  \Tr(\cR_1 X)
  =(1-e^{-q\gamma_2})^{m/q}(1-e^{-r\gamma_3})^{m/r'}
    \Tr\!\left[\Phi_t(S_1XS_1,e^{-u_2\hat{N}})e^{-u_3\hat{N}}\right].
\]
Note that $\Tr(\cR_1 X)$ equivalently gives a linear operator on $S_1XS_1$. We denote its Riesz representation as
\[\Tr(\cR_1 X)=\Tr(\widetilde{\cR}_1 S_1XS_1).\]
Since $\cR_1$ is thermal, we only need to foucus on the temperature constant. Put 
\[\widetilde{\cR}_1\propto e^{v_1\hat{N}},\qquad \cR_1\propto e^{-(v_1+\beta_1)\hat{N}}.\]
The Euler equation of $i=1$ asks $\cR_1\propto e^{-(p-1)\gamma_1\hat{N}}$, hence \((p-1)\gamma_1=v_1+\beta_1\). Together with
\(u_1=\gamma_1+\beta_1\), this yields
\[
  \gamma_1=\frac{u_1+v_1}{p},
  \qquad
  \beta_1=\frac{u_1}{p'}-\frac{v_1}{p}.
\]
Hence we only need to decide $u_1,v_1$. In \eqref{eq:thermal-parameters}, we already give the value of $u_i$.  To decide $v_1$, the trace formula gives
\[
\begin{aligned}
 \Tr(\widetilde{\mathcal R}_1 X)
&=\frac{1}{(2\pi)^m}\int_{\mathbb R^{2m}}
  \chi_{\Phi_t(X,e^{-u_2\hat{N}})}(\xi)\,
  \chi_{e^{-u_3\hat{N}}}(-\xi)\,d\xi\\
&\propto \frac{1}{(2\pi)^m}
  \int_{\mathbb R^{2m}}\chi_X(\sqrt{w_1}\xi)
  \exp\!\left(-\frac{B_1|\xi|^2}{4}\right)d\xi
\end{aligned}
\]
where
\[B_1=w_2\coth(u_2/2)+w_3\coth(u_3/2)+2t.\]
On the other hand,
\begin{align*}
\Tr(e^{-v\hat{N}}X)
\propto \frac{w_1^m}{(2\pi)^m}
  \int_{\mathbb R^{2m}}
  \chi_X(\sqrt{w_1}\,\xi)
  \exp\!\left(-\frac{w_1\coth(v/2)|\xi|^2}{4}\right)\,d\xi.
\end{align*}
These give the identity
\[
w_1\coth(v_1/2)=B_1,
\qquad
v_1=\log\frac{B_1+w_1}{B_1-w_1}.
\]

The same calculation applies to \(A_2\), with \(q\) in place of \(p\). Then the input-output relation decides all parameters . Since the thermal states natrually satisfy the Schwartz properties and zero first moment, we actually give out the candidates for the maximizers.

\begin{remark}
Note that we directly give $u_i$ by $s$. Indeed, for all these parameters, there is one degree of freedom (induced by $s$). Our choice here is motivated by the
the diffusing coefficient ratios in the heat-flow proof of
Young's inequality \cite{BennettBez2009}. We do not know whether a different choice of \(u_i\)
would lead to a simpler proof.
\end{remark}

\begin{lemma}\label{lem:thermal-calibration}
Following the choice of the parameters in
\eqref{eq:thermal-parameters}, put
\[
 A_i^{\mathrm{th}}=(1-e^{-a_i\gamma_i})^{m/a_i}e^{-\gamma_i\hat{N}}
 \quad(i=1,2,3),
 \qquad M_{t,s}^{\mathrm{th}}=\|\Phi_{t,s}(A_1^{\mathrm{th}},A_2^{\mathrm{th}})\|_r .
\]
Then
\begin{equation}\label{eq:thermal-value}
 M_{t,s}^{\mathrm{th}}=
 \left[
 \frac{\prod_i(1-e^{-a_i\gamma_i})^{1-\lambda_i}}
 {\frac12\prod_i(1-e^{-u_i})
        \left(\sum_i w_i\coth(u_i/2)+2t\right)}
 \right]^m .
\end{equation}
\end{lemma}

\begin{proof}
The preceding computation already checks the Euler equations. Direct compuatation gives $M_{t,s}^{\mathrm{th}}$.
\end{proof}

\section{$M_{t,s}$ has only thermal maximiers}\label{sec:maximizer-eq}

In the proof of \cite[Theorem~4.5]{Lieb1990Gaussian}, Lieb tensors an arbitrary
maximizer  with a known Gaussian maximizer. Then he proved that the tensor product
is again a maximizer and finially force all maximizers to be Gaussian. In this section, we adapt this philosophy. We are going to mix arbitrary maximizers with the given thermal candidates, and prove that non-thermal maximizers will lead to contradiction.

\subsection{Maximizers Equations}
Before the mixing, we show that any maximizer natrually induces a positive definite quandratic form. For $\alpha>1$, put
\[
 \delta_{\alpha-1}(x,y)
 =
 \begin{cases}
 \displaystyle\frac{x^{\alpha-1}-y^{\alpha-1}}{x-y},
     & x\ne y,\\[1.2ex]
 (\alpha-1)x^{\alpha-2},
     & x=y.
 \end{cases}
\]
Let $A>0$ belong to $\s_\alpha(\mathcal{H})$, with its its spectral decomposition
\(
A=\sum_i \lambda_i P_i
\). Taking the second-order derivative gives
\begin{equation*}
 \left.
 \frac{d^2}{d\varepsilon^2}
 \Tr |A+\varepsilon H|^\alpha
 \right|_{\varepsilon=0}
 =\alpha\sum_{i,j}\delta_{\alpha-1}(\lambda_i,\lambda_j)\|P_iHP_j\|_2^2
=:\alpha h_\alpha^A(H).
\end{equation*}

 Let $(A_1,A_2)$ be a positive normalized maximizer of
\[
 \mathcal J_{\Phi_{t,s}}(A_1,A_2)
 =\|\Phi_{t,s}(A_1,A_2)\|_r.
\]
For a pertubation $H=(H_1,H_2)\in \mathcal{B(H)\otimes B(H)}$, write

 \begin{equation}\label{G_H}
 G_H
 =
 \frac{
 \Phi_{t,s}(H_1,A_2)
 +
 \Phi_{t,s}(A_1,H_2)}
 {\|\Phi_{t,s}(A_1,A_2)\|_r},\end{equation}
\begin{equation}\label{m-H}
m(H)
 =
 \frac{
 \Re\Tr\left[
 A_3^{r-1}
 \Phi_{t,s}(H_1^*,H_2)
 \right]}
 {\|\Phi_{t,s}(A_1,A_2)\|_r}.
 \end{equation}
The possible perturbation on the two unit spheres satisfies
\begin{equation*}
 \Tr(A_i^{a_i-1}H_i)=0,
 \qquad i=1,2.
\end{equation*}
Since $(A_1,A_2)$ is a maximizing pair,  differentiation of
$\mathcal J_{\Phi_{t,s}}$ gives
 \begin{equation}\label{Delta'}
 0\le
 -\frac{1}{\alpha}D^2\mathcal J_{\Phi_{t,s}}(A_1,A_2)[H,H]=
 \sum_{i=1}^2h_{a_i}^{A_i}(H_i)
 -2m(H)
 -h_{a_3}^{A_3}(G_H).
\end{equation}

\medskip

Formula \eqref{Delta'} indeed gives a positive definite quadratic form. In the following, we will see that, the mixing with the thermal operators  brings another quadratic form. 

For a pair of maximizers $(A_1,A_2)$, we first mix them with $A_1^{\mathrm{th}},A_2^{\mathrm{th}}$. Put 
\[\mathscr{A}_i=A_i\otimes A_i^{\mathrm{th}},\qquad i=1,2,3\] 
Let \(L=\hat{a}^{\dagger}\otimes\hat{a}-\hat{a}\otimes\hat{a}^{\dagger}\) and \(V_\theta=e^{\theta L}\). In fact
\[
 V_\theta=U_{\cos^2\theta},\qquad 0\le\theta\le\pi/2.
\]
We do this change of variables for $\theta=0$ corresponds to  transmissivity $\eta=1$, which simplifies the latter computation.

The following proposition includes the formulae we will use in taking the derivatives along the mixing. We give the proof in Appendix~\ref{app:thermal-identities}. For convenience, we abbreviate
\begin{equation*}
 \tau_i=
 \sqrt{
 \frac{e^{-\beta_i}(1-e^{-v_i})}
      {1-e^{-u_i}}
 },
 \qquad
 d_i=\frac{\tau_i}{\sqrt{1-e^{-a_i\gamma_i}}}.
\end{equation*}
\begin{proposition}\label{prop:thermal-identities}
With the notation above,
\begin{equation}\label{thermal-id}
\begin{aligned}
(M_{t,s}^{\mathrm{th}})^{-1}
\Phi_{t,s}(A_1^{\mathrm{th}}\hat{a},A_2^{\mathrm{th}})
&=\tau_3\sqrt{1-e^{-a_3\gamma_3}}\,d_1 A_3^{\mathrm{th}}\hat{a},\\
(M_{t,s}^{\mathrm{th}})^{-1}
\Phi_{t,s}(A_1^{\mathrm{th}},A_2^{\mathrm{th}}\hat{a})
&=\tau_3\sqrt{1-e^{-a_3\gamma_3}}\,d_2 A_3^{\mathrm{th}}\hat{a}.
\end{aligned}
\end{equation}
Moreover,
\begin{equation}\label{id3}
(M_{t,s}^{\mathrm{th}})^{-1}
\Tr\!\left[
(A_3^{\mathrm{th}})^{r-1}
\Phi_{t,s}(A_1^{\mathrm{th}}\hat{a},
           \hat{a}^{\dagger}A_2^{\mathrm{th}})
\right]
=-d_1d_2.
\end{equation}
\end{proposition}

We first take the first-order derivative. Define $\mathscr{A}_i(\theta)=V_\theta\mathscr{A}_i V_\theta^*$. Since
$\hat{a}A_i^{\mathrm{th}}=e^{-\gamma_i}A_i^{\mathrm{th}}\hat{a}$, we have
\begin{align*}
 \mathscr{A}_i'(0)=[L,\mathscr{A}_i]
 &=\hat{a}^{\dagger}A_i\otimes\hat{a}A_i^{\mathrm{th}}
  -\hat{a}A_i\otimes\hat{a}^{\dagger}A_i^{\mathrm{th}}
  -A_i\hat{a}^{\dagger}\otimes A_i^{\mathrm{th}}\hat{a}
  +A_i\hat{a}\otimes A_i^{\mathrm{th}}\hat{a}^{\dagger}\\
  &=-\frac{1}{d_i}
 \bigl(F_i^*\otimes A_i^{\mathrm{th}}\hat{a}
       + F_i\otimes \hat{a}^{\dagger}A_i^{\mathrm{th}}\bigr),
\end{align*}
where
\begin{equation}\label{F_i}
F_i=d_i(\hat{a}A_i-e^{-\gamma_i}A_i\hat{a})
\end{equation}
For $i=3$, the convolution property and Gaussian invariance under rotation give
\begin{equation}\label{eq:common-rotation-output}
 \Phi_{t,s}^{\otimes2}\bigl(\mathscr{A}_1(\theta),\mathscr{A}_2(\theta)\bigr)
     =M_{t,s}^{\mathrm{th}}\|\Phi_{t,s}(A_1,A_2)\|_r \mathscr{A}_3(\theta).
\end{equation}
Differentiating at $\theta=0$ gives
\[
 M_{t,s}^{\mathrm{th}}\|\Phi_{t,s}(A_1,A_2)\|_r \mathscr{A}_3'(0)
 =
 \Phi_{t,s}^{\otimes 2}(\mathscr{A}_1'(0),\mathscr{A}_2)
 +
 \Phi_{t,s}^{\otimes 2}(\mathscr{A}_1,\mathscr{A}_2'(0)).
\]
Substituting the formulae for $\mathscr{A}_1'(0)$ and $\mathscr{A}_2'(0)$, we obtain
\[
\begin{aligned}
M_{t,s}^{\mathrm{th}}\|\Phi_{t,s}(A_1,A_2)\|_r \mathscr{A}_3'(0)&=-\frac{1}{d_1}\Phi_{t,s}(F_1^*,A_2)
  \otimes \Phi_{t,s}(A_1^{\mathrm{th}}\hat{a},A_2^{\mathrm{th}})\\
&\quad-\frac{1}{d_1}\Phi_{t,s}(F_1,A_2)
  \otimes \Phi_{t,s}(\hat{a}^{\dagger}A_1^{\mathrm{th}},A_2^{\mathrm{th}})\\
&\quad-\frac{1}{d_2}\Phi_{t,s}(A_1,F_2^*)
  \otimes \Phi_{t,s}(A_1^{\mathrm{th}},A_2^{\mathrm{th}}\hat{a})\\
&\quad-\frac{1}{d_2}\Phi_{t,s}(A_1,F_2)
  \otimes \Phi_{t,s}(A_1^{\mathrm{th}},\hat{a}^{\dagger}A_2^{\mathrm{th}}).
\end{aligned}
\]
Applying \eqref{thermal-id} and its
adjoint form, we obtain
\[
\begin{aligned}
\mathscr{A}_3'(0)
={}&-\tau_3\sqrt{1-e^{-a_3\gamma_3}}\biggl(
 \frac{\Phi_{t,s}(F_1^*,A_2)+\Phi_{t,s}(A_1,F_2^*)}
      {\|\Phi_{t,s}(A_1,A_2)\|_r}
 \otimes A_3^{\mathrm{th}}\hat{a}\\
&\hspace{32mm}+
 \frac{\Phi_{t,s}(F_1,A_2)+\Phi_{t,s}(A_1,F_2)}
      {\|\Phi_{t,s}(A_1,A_2)\|_r}
 \otimes \hat{a}^{\dagger}A_3^{\mathrm{th}}
 \biggr).
\end{aligned}
\]
Note that
\[
\frac{\Phi_{t,s}(F_1^*,A_2)+\Phi_{t,s}(A_1,F_2^*)}
     {\|\Phi_{t,s}(A_1,A_2)\|_r}=G_F^*,\quad
\frac{\Phi_{t,s}(F_1,A_2)+\Phi_{t,s}(A_1,F_2)}
     {\|\Phi_{t,s}(A_1,A_2)\|_r}=G_F.
\]
This gives
\begin{equation}\label{eq:output-orbit-tangent}
\mathscr{A}_3'(0)
=-\tau_3\sqrt{1-e^{-a_3\gamma_3}}\,
\bigl(G_F^*\otimes A_3^{\mathrm{th}}\hat{a}
      +G_F\otimes\hat{a}^{\dagger}A_3^{\mathrm{th}}\bigr).
\end{equation}
Comparing with
\[
\mathscr{A}_3'(0)
=[L,\mathscr{A}_3]=-\bigl(A_3\hat{a}^{\dagger}
         -e^{-\gamma_3}\hat{a}^{\dagger}A_3\bigr)
       \otimes A_3^{\mathrm{th}}\hat{a}
  -\bigl(\hat{a}A_3-e^{-\gamma_3}A_3\hat{a}\bigr)
       \otimes \hat{a}^{\dagger}A_3^{\mathrm{th}}.
\]
This yields
\begin{equation}\label{eq:grad-id}
G_F
=\frac{\hat{a}A_3-e^{-\gamma_3}A_3\hat{a}}
       {\tau_3\sqrt{1-e^{-a_3\gamma_3}}}.
\end{equation}

\medskip

Next, we are going to compute the second-order derivatives. Denote that
\[
\begin{aligned}
\Tr(\cR_1^A X)=\Tr\!\left[A_3^{r-1}\Phi_{t,s}(X,A_2)\right],&\qquad
\Tr(\cR_1^{\mathrm{th}}X)
=\Tr\!\left[(A_3^{\mathrm{th}})^{r-1}
             \Phi_{t,s}(X,A_2^{\mathrm{th}})\right],\\
\Tr(\cR_2^A X)=\Tr\!\left[A_3^{r-1}\Phi_{t,s}(A_1,X)\right],&\qquad
\Tr(\cR_2^{\mathrm{th}}X)
=\Tr\!\left[(A_3^{\mathrm{th}})^{r-1}
             \Phi_{t,s}(A_1^{\mathrm{th}},X)\right].
\end{aligned}
\]
For the tensor product, set
\[
\cR_i^{\mathscr{A}}:=\cR_i^A\otimes\cR_i^{\mathrm{th}},
\qquad i=1,2.
\]
The Euler equations in Proposition~\ref{prop:regularized-maximizer} give
\begin{equation}\label{eq:tensorR}
\cR_i^{\mathscr{A}}
=\|\Phi_{t,s}(A_1,A_2)\|_r M_{t,s}^{\mathrm{th}}\,
 A_i^{a_i-1}\otimes(A_i^{\mathrm{th}})^{a_i-1}
=\|\Phi_{t,s}(A_1,A_2)\|_r M_{t,s}^{\mathrm{th}}\,
 \mathscr{A}_i^{a_i-1}.
\end{equation}
Taking the second-order derivatives of $\Phi_{t,s}^{\otimes2}\bigl(\mathscr{A}_1(\theta),\mathscr{A}_2(\theta)\bigr)$ along $\theta$, we obtain
\[
M_{t,s}^{\mathrm{th}}\|\Phi_{t,s}(A_1,A_2)\|_r\,\mathscr{A}_3^{\prime\prime}(0)
=\Phi_{t,s}^{\otimes2}(\mathscr{A}_1^{\prime\prime}(0),\mathscr{A}_2)
   +\Phi_{t,s}^{\otimes2}(\mathscr{A}_1,\mathscr{A}_2^{\prime\prime}(0))+2\Phi_{t,s}^{\otimes2}(\mathscr{A}_1^{\prime}(0),\mathscr{A}_2^{\prime}(0)).
\]
Multiplying by \(\mathscr{A}_3^{r-1}\) and taking the trace, we obtain
\[
M_{t,s}^{\mathrm{th}}\|\Phi_{t,s}(A_1,A_2)\|_r\,
 \Tr\!\left(\mathscr{A}_3^{r-1}\mathscr{A}_3^{\prime\prime}(0)\right)=
 \sum_{i=1}^2\Tr\!\left(\cR_i^{\mathscr{A}}\mathscr{A}_i^{\prime\prime}(0)\right)
 +2\Tr\!\left[
   \mathscr{A}_3^{r-1}
   \Phi_{t,s}^{\otimes2}(\mathscr{A}_1^{\prime}(0),\mathscr{A}_2^{\prime}(0))
 \right].
\]
The identity \eqref{eq:tensorR} gives
\[
\Tr\!\left(\cR_i^{\mathscr{A}}\mathscr{A}_i''\right)
=M_{t,s}^{\mathrm{th}}\|\Phi_{t,s}(A_1,A_2)\|_r\,
 \Tr\!\left(\mathscr{A}_i^{a_i-1}\mathscr{A}_i''\right).
\]
Substituting this identity back gives
\begin{equation}\label{eq:rotation-second-variation}
\Tr\!\left(\mathscr{A}_3^{r-1}\mathscr{A}_3''\right)
 -\sum_{i=1}^2\Tr\!\left(\mathscr{A}_i^{a_i-1}\mathscr{A}_i''\right)=
 \frac{2}{M_{t,s}^{\mathrm{th}}\|\Phi_{t,s}(A_1,A_2)\|_r}
 \Tr\!\left[
   \mathscr{A}_3^{r-1}
   \Phi_{t,s}^{\otimes2}(\mathscr{A}_1',\mathscr{A}_2')
 \right].
\end{equation}

We now evaluate the trace on the right.  Since
\[
 \mathscr{A}_i'(0)
 =-d_i^{-1}
 \bigl(F_i^*\otimes A_i^{\mathrm{th}}\hat{a}+F_i\otimes \hat{a}^{\dagger}A_i^{\mathrm{th}}\bigr)
\]
and
\(
 \mathscr{A}_3^{r-1}
 =
 A_3^{r-1}
 \otimes (A_3^{\mathrm{th}})^{r-1}
\), we have
\[
\begin{aligned}
\Tr\!\left[
 \mathscr{A}_3^{r-1}
 \Phi_{t,s}^{\otimes2}(\mathscr{A}_1'(0),\mathscr{A}_2'(0))
 \right]&=\frac1{d_1d_2}
 \Tr\!\left[
 A_3^{r-1}
 \Phi_{t,s}(F_1^*,F_2^*)
 \right]
 \Tr\!\left[
 (A_3^{\mathrm{th}})^{r-1}\Phi_{t,s}(A_1^{\mathrm{th}}\hat{a},A_2^{\mathrm{th}}\hat{a})
 \right]\\
&\quad+\frac1{d_1d_2}
 \Tr\!\left[
 A_3^{r-1}
 \Phi_{t,s}(F_1^*,F_2)
 \right]
 \Tr\!\left[
 (A_3^{\mathrm{th}})^{r-1}\Phi_{t,s}(A_1^{\mathrm{th}}\hat{a},\hat{a}^{\dagger}A_2^{\mathrm{th}})
 \right]\\
&\quad+\frac1{d_1d_2}
 \Tr\!\left[
 A_3^{r-1}
 \Phi_{t,s}(F_1,F_2^*)
 \right]
 \Tr\!\left[
 (A_3^{\mathrm{th}})^{r-1}\Phi_{t,s}(\hat{a}^{\dagger}A_1^{\mathrm{th}},A_2^{\mathrm{th}}\hat{a})
 \right]\\
&\quad+\frac1{d_1d_2}
 \Tr\!\left[
 A_3^{r-1}
 \Phi_{t,s}(F_1,F_2)
 \right]
 \Tr\!\left[
 (A_3^{\mathrm{th}})^{r-1}\Phi_{t,s}(\hat{a}^{\dagger}A_1^{\mathrm{th}},\hat{a}^{\dagger}A_2^{\mathrm{th}})
 \right].
\end{aligned}
\]
The first and fourth entries vanish by gauge invariance.  By
\eqref{id3} and its adjoint, the second and third entries are both equal to $-M_{t,s}^{\mathrm{th}}d_1d_2$.  Hence
\[
\begin{aligned}
\Tr\!\left[
 \mathscr{A}_3^{r-1}
 \Phi_{t,s}^{\otimes2}(\mathscr{A}_1'(0),\mathscr{A}_2'(0))
 \right]=&-M_{t,s}^{\mathrm{th}}
 \Tr\!\left[
 A_3^{r-1}
 \Phi_{t,s}(F_1^*,F_2)
 \right]-M_{t,s}^{\mathrm{th}}
 \Tr\!\left[
 A_3^{r-1}
 \Phi_{t,s}(F_1,F_2^*)
 \right]\\
=&-2M_{t,s}^{\mathrm{th}}\|\Phi_{t,s}(A_1,A_2)\|_r\,m(F).
\end{aligned}
\]
Replacing it in  \eqref{eq:rotation-second-variation} gives
\[
 \Tr \mathscr{A}_3^{r-1}\mathscr{A}_3^{\prime\prime}(0)
 -\sum_{i=1}^2\Tr \mathscr{A}_i^{a_i-1}\mathscr{A}_i^{\prime\prime}(0)
 =-4m(F).
\]

Besides, since \(\mathscr A_i^{\prime}=[L,\mathscr A_i]\) and
\(\mathscr A_i^{\prime\prime}=[L,\mathscr A_i^{\prime}]\),  we have
\[
-\Tr(\mathscr A_i^{a_i-1}\mathscr A_i^{\prime\prime}(0))
=\Tr\!\left([L,\mathscr A_i^{a_i-1}]\mathscr A_i^{\prime}(0)\right).
\]
For fixed \(i\), write the spectral decomposition as \(\mathscr A_i=\sum_k\lambda_k P_k\). Then
\[
[L,\mathscr A_i^{a_i-1}]
=\sum_{k,\ell}
  \delta_{a_i-1}(\lambda_k,\lambda_\ell)\,
  P_k\mathscr A_i^{\prime}(0)P_\ell.
\]
It follows that
\[
-\Tr(\mathscr A_i^{a_i-1}\mathscr A_i^{\prime\prime}(0))
=\sum_{k,\ell}\delta_{a_i-1}(\lambda_k,\lambda_\ell)
   \|P_k\mathscr A_i^{\prime}(0)P_\ell\|_2^2
=h_{a_i}^{\mathscr A_i}(\mathscr A_i').
\]
This further gives
\begin{equation}\label{Delta-F}
\sum_{i=1}^2 h_{a_i}^{\mathscr A_i}(\mathscr A_i'(0))
 +4m(F)
 - h_r^{\mathscr A_3}(\mathscr A_3'(0))
=0.
\end{equation}

Let us now extract another useful quadratic form from \eqref{Delta-F}.
Write $A_i=\sum_j\lambda_jP_j$. We have
\[
\mathscr A_i=A_i\otimes A_i^{\mathrm{th}}
=(1-e^{-a_i\gamma_i})^{1/a_i}
\sum_{j,n\ge 0}\lambda_j e^{-n\gamma_i}
P_j\otimes |n\rangle\langle n|.
\]Hence
\begin{align*}
d_i^2 h_{a_i}^{\mathscr A_i}(\mathscr A_i'(0))&=h_{a_i}^{\mathscr A_i}\!\left(
F_i^*\otimes A_i^{\mathrm{th}}\hat a
+F_i\otimes\hat a^\dagger A_i^{\mathrm{th}}\right)\\
&=
\sum_{j,k}\sum_{n,n'\geq 0}
\delta_{a_i-1}\!\left(
(1-e^{-a_i\gamma_i})^{1/a_i}e^{-n\gamma_i}\lambda_j,\,
(1-e^{-a_i\gamma_i})^{1/a_i}e^{-n^\prime\gamma_i}\lambda_k
\right)\\
&\qquad\times
\left\|
(P_j\otimes|n\rangle\langle n|)
\bigl(F_i^*\otimes A_i^{\mathrm{th}}\hat a
      +F_i\otimes\hat a^\dagger A_i^{\mathrm{th}}\bigr)
(P_k\otimes|n^\prime\rangle\langle n^\prime|)
\right\|_2^2\\
&=
2\sum_{j,k}\sum_{n\geq 0}
\delta_{a_i-1}\!\left(
(1-e^{-a_i\gamma_i})^{1/a_i}e^{-(n+1)\gamma_i}\lambda_j,\,
(1-e^{-a_i\gamma_i})^{1/a_i}e^{-n\gamma_i}\lambda_k
\right)\\
&\qquad\times
(n+1)(1-e^{-a_i\gamma_i})^{2/a_i}e^{-2n\gamma_i}
\|P_jF_iP_k\|_2^2\\
&=
2(1-e^{-a_i\gamma_i})\sum_{j,k}\sum_{n\geq 0}
(n+1)e^{-na_i\gamma_i}
\delta_{a_i-1}(e^{-\gamma_i}\lambda_j,\lambda_k)
\|P_jF_iP_k\|_2^2\\
&=
\frac{2}{1-e^{-a_i\gamma_i}}
\sum_{j,k}\delta_{a_i-1}(e^{-\gamma_i}\lambda_j,\lambda_k)
\|P_jF_iP_k\|_2^2.
\end{align*}
For $A=\sum_j\lambda_jP_j$ and $z>0$, define
\begin{equation}\label{eq:power-forms}
 E_{\alpha,z}^A(H)
 =\sum_{j,k}\delta_{\alpha-1}(z\lambda_j,\lambda_k)
       \|P_jHP_k\|_2^2
 =\left\langle H,\delta_{\alpha-1}(zL_A,R_A)H\right\rangle .
\end{equation}
Such definiton then gives
\[
 h_{a_i}^{\mathscr A_i}\bigl(\mathscr A_i'(0)\bigr)
 =\frac{2}{\tau_i^2}E_{a_i,e^{-\gamma_i}}^{A_i}(F_i),
 \qquad i=1,2,
 \qquad
 h_r^{\mathscr A_3}\bigl(\mathscr A_3'(0)\bigr)
 =2\tau_3^2 E_{r,e^{-\gamma_3}}^{A_3}(G_F).
\]
Inputting the notions in \eqref{m-H}, \eqref{G_H} and \eqref{eq:power-forms}, we rewrite \eqref{Delta-F} as
\begin{equation*}
 2\Big(\sum_{i=1}^2\frac{1}{\tau_i^2}
     E_{a_i,e^{-\gamma_i}}^{A_i}(F_i)+2m(F)-\tau_3^2
 E_{a_3,e^{-\gamma_3}}^{A_3}(G_F) \Big)=0 .
\end{equation*}

For $H=(H_1,H_2)$, define
\begin{equation}\label{Delta-H}
 \Delta(H)=
 \sum_{i=1}^2\frac{1}{\tau_i^2}E_{a_i,e^{-\gamma_i}}^{A_i}(H_i)
 +2m(H)-\tau_3^2 E_{r,e^{-\gamma_3}}^{A_3}(G_H).
\end{equation}
\eqref{Delta-F} is indeed the following

\begin{lemma}\label{prop:thermal-ward}
For a pair of maximizer $(A_1,A_2)$,
\begin{equation*}
 \Delta(F)
=\sum_{i=1}^2\frac{1}{\tau_i^2}
     E_{a_i,e^{-\gamma_i}}^{A_i}(F_i)+2m(F)-\tau_3^2
 E_{a_3,e^{-\gamma_3}}^{A_3}(G_F)=0 .
\end{equation*}
\end{lemma}

\subsection{Positive definiteness of $\Delta$}\label{sec:thermal-max}
In this section, for fixed $t>0$ and sufficiently small $s>0$, we will show that
$\Delta(H)>0$ whenever $H\ne0$.

Recall that for $H=(H_1,H_2)$, \eqref{Delta'} gives
\begin{equation*}
 0\le
 \sum_{i=1}^2h_{a_i}^{A_i}(H_i)
 -2m(H)
 -h_{a_3}^{A_3}(G_H).
\end{equation*}
Denote
\begin{equation}\label{def-Delta'}
\Delta^\prime(H)=-\sum_{i=1}^2 h_{a_i}^{A_i}(H_i)+2m(H)
 +h_{a_3}^{A_3}(G_H).
\end{equation}
We aim to compare $\Delta(H)$ with $\Delta'(H)$, and prove that
\[
 \Delta(H)=
 \sum_{i=1}^2\frac{1}{\tau_i^2}E_{a_i,e^{-\gamma_i}}^{A_i}(H_i)
 +2m(H)-\tau_3^2 E_{r,e^{-\gamma_3}}^{A_3}(G_H)>0
\]
for every nonzero $H$.

We first estimate $m(H)$. Put \(A=A_1\otimes A_2\) .
For \(H_i\) of finite spectral support, set
\[
 K_i=A_i^{-1/2}H_iA_i^{-1/2},
 \qquad K=K_1\otimes I+I\otimes K_2.
\]
With this choice,
\[
 \frac{\Phi_{t,s}(A^{1/2}KA^{1/2})}
      {\|\Phi_{t,s}(A_1,A_2)\|_r}
 =
 \frac{\Phi_{t,s}(H_1,A_2)+\Phi_{t,s}(A_1,H_2)}
      {\|\Phi_{t,s}(A_1,A_2)\|_r}
 =G_H.
\]
Besides, \(A^{1/2}K^*KA^{1/2}\) includes
\(H_1^*\otimes H_2\) and \(H_1\otimes H_2^*\), which brings
\[
 \frac{2\Re\Tr\!\left[A_3^{r-1}\Phi_{t,s}(H_1^*,H_2)\right]}
      {\|\Phi_{t,s}(A_1,A_2)\|_r}
 =2m(H).
\]

\begin{remark}
Let \(P_{n}\uparrow I\) be finite-rank projections.
For \(H_i\in\mathcal H_i\), set
\[
H_{i,n}=P_{n}H_iP_{n}
-\frac{\Tr(A_i^{a_i-1}P_{n}H_iP_{n})}
       {\Tr(A_i^{a_i}P_{n})}\,A_iP_{n}.
\]
Then \(H_{i,n}\) is centered, has finite spectral support, and converges
to \(H_i\) in \(\mathcal H_i\). Hence the finite spectral support assumption is without the loss of generality.
\end{remark}

Since \(\Phi_{t,s}\) is completely positive,
the normalization
\[
 \mathcal E(\,\cdot\,)=
 \Phi_{t,s}(A_1,A_2)^{-1/2}
\Phi_{t,s}(A^{1/2}\,\cdot\,A^{1/2})
 \Phi_{t,s}(A_1,A_2)^{-1/2}
\]
is unital and completely positive. Hence
\[\mathcal E(K)^*\mathcal E(K)\le\mathcal E(K^*K)\]
by the property of Schwarz map \cite{Kadison1952,Choi1974}. Since \(\mathcal E(K)=A_3^{-1/2}G_HA_3^{-1/2}\), traciality gives
\[
 \Tr\!\left[A_3^r\mathcal E(K)^*\mathcal E(K)\right]
 =\Tr\!\left[A_3^{r-1}G_H^*A_3^{-1}G_H\right].
\]
Besides, write
\[
 K^*K
 =K_1^*K_1\otimes I+I\otimes K_2^*K_2
  +K_1^*\otimes K_2+K_1\otimes K_2^*.
\]
By the Euler equations, for $T_i=T_i\otimes I$
on the $i$th input factor,
\begin{equation*}
 \Tr[A_3^r\mathcal E(T_i)]
 =\Tr(A_i^{a_i}T_i),\qquad i=1,2 .
\end{equation*}
Hence the first two terms contribute
\[
 \sum_{i=1}^2\Tr(A_i^{a_i}K_i^*K_i)
 =\sum_{i=1}^2\Tr(A_i^{a_i-1}H_i^*A_i^{-1}H_i).
\]
The last two terms contribute
\[
 \frac{2\Re\Tr\!\left[A_3^{r-1}
       \Phi_{t,s}(H_1^*,H_2)\right]}
      {\|\Phi_{t,s}(A_1,A_2)\|_r}
 =2m(H).
\]
Then \(\mathcal E(K)^*\mathcal E(K)\le\mathcal E(K^*K)\) give
\begin{equation}\label{sch}
 \Tr\!\left(A_3^{r-1}G_H^*A_3^{-1}G_H\right)
 \le \sum_{i=1}^2\Tr(A_i^{a_i-1}H_i^*A_i^{-1}H_i)+2m(H).
\end{equation}
Applying the same argument to \(KK^*\) gives 
\begin{equation}\label{sch2}
 \Tr\!\left(A_3^{r-1}G_HA_3^{-1}G_H^*\right)
 \le \sum_{i=1}^2\Tr(A_i^{a_i-1}H_iA_i^{-1}H_i^*)+2m(H).
\end{equation}

\begin{remark}
Substituting \eqref{sch} into the definition of $\Delta(H)$ gives
\begin{align*}
\Delta(H)\geq{}&
\sum_{i=1}^2\left[
 \frac{1}{\tau_i^2}E_{a_i,e^{-\gamma_i}}^{A_i}(H_i)
 -\Tr\!\left(A_i^{a_i-1}H_i^*A_i^{-1}H_i\right)
\right]\\
&+\left[
 \Tr\!\left(A_3^{r-1}G_H^*A_3^{-1}G_H\right)
 -\tau_3^2 E_{r,e^{-\gamma_3}}^{A_3}(G_H)
\right].
\end{align*}
Write
$A_i=\sum_x xP_x$. By \eqref{eq:power-forms},
\begin{align*}
\frac{1}{\tau_i^2}E_{a_i,e^{-\gamma_i}}^{A_i}(H_i)
-\Tr\!\left(A_i^{a_i-1}H_i^*A_i^{-1}H_i\right)=
\sum_{x,y}
\left(
\frac{1}{\tau_i^2}\delta_{a_i-1}(e^{-\gamma_i}x,y)
-\frac{y^{a_i-1}}{x}
\right)\|P_xH_iP_y\|_2^2.
\end{align*}
For fixed $y>0$, as $x\to 0^+$, the first term in the coefficient
tends to $\tau_i^{-2}y^{a_i-2}$, while $y^{a_i-1}/x$ tends to
infinity. The estimate from $KK^*$ replaces $y^{a_i-1}/x$ by
$x^{a_i-1}/y$, which tends to infinity as $y\to 0^+$ with $x>0$
fixed. Thus each estimate has negative input coefficients in one
of these two regimes. We next combine the two estimates.
\end{remark}

Recall that
\[
 2m(H)=\sum_{i=1}^2 h_{a_i}^{A_i}(H_i)
       -h_r^{A_3}(G_H)+\Delta'(H).
\]
 Substituting into \eqref{sch} and \eqref{sch2} gives
\begin{equation}\label{sch-ineq}
\begin{aligned}
 -\Delta'(H)+h_r^{A_3}(G_H)+\Tr\!\left(A_3^{r-1}G_H^*A_3^{-1}G_H\right)
 &\le \sum_{i=1}^2
 \left[
 h_{a_i}^{A_i}(H_i)
 +\Tr\!\left(A_i^{a_i-1}H_i^*A_i^{-1}H_i\right)
 \right],\\
 -\Delta'(H)+h_r^{A_3}(G_H)+\Tr\!\left(A_3^{r-1}G_HA_3^{-1}G_H^*\right)
 &\le \sum_{i=1}^2
 \left[
 h_{a_i}^{A_i}(H_i)
 +\Tr\!\left(A_i^{a_i-1}H_iA_i^{-1}H_i^*\right)
 \right].
\end{aligned}
\end{equation}

For $A\in \mathcal{B(H)_+}$, write \(A=\sum_i\lambda_i P_i\) for its spectral decomposition. We obtain from \eqref{eq:power-forms}
\[
\begin{aligned}
 h_\alpha^{A}(H)+\Tr\!\left(A^{\alpha-1}H^*A^{-1}H\right)
 &=\sum_{i,j}
 \left(
 \delta_{\alpha-1}(\lambda_i,\lambda_j)
 +\frac{\lambda_j^{\alpha-1}}{\lambda_i}
 \right)\|P_iHP_j\|_2^2\\
 &=\sum_{i,j}
 \frac{\delta_\alpha(\lambda_i,\lambda_j)}{\lambda_i}
 \|P_iHP_j\|_2^2,
\end{aligned}
\]
and similarly
\[
 h_\alpha^A(H)+\Tr\!\left(A^{\alpha-1}HA^{-1}H^*\right)=\sum_{i,j}
 \frac{\delta_\alpha(\lambda_i,\lambda_j)}{\lambda_j}
 \|P_iHP_j\|_2^2.
\]
To express the left-hand side in the form \(h_\alpha^A(\,\cdot\,)\), we have
\[
 \frac{\delta_{\alpha-1}(x,y)}{\delta_\alpha(x,y)/x}
 =\frac{x\,\delta_{\alpha-1}(x,y)}{\delta_\alpha(x,y)},
 \qquad
 \frac{\delta_{\alpha-1}(x,y)}{\delta_\alpha(x,y)/y}
 =\frac{y\,\delta_{\alpha-1}(x,y)}{\delta_\alpha(x,y)}.
\]
Putting \(z=x/y\), we have
\[
 \frac{\delta_{\alpha-1}(x,y)}{\delta_\alpha(x,y)}
 =\frac{x^{\alpha-1}-y^{\alpha-1}}{x^\alpha-y^\alpha}
 =\frac{1}{y}\,\frac{z^{\alpha-1}-1}{z^\alpha-1}.
\]
Hence 
\[
 \frac{x\,\delta_{\alpha-1}(x,y)}{\delta_\alpha(x,y)}
 =z\,\frac{z^{\alpha-1}-1}{z^\alpha-1},
 \qquad
 \frac{y\,\delta_{\alpha-1}(x,y)}{\delta_\alpha(x,y)}
 =\frac{z^{\alpha-1}-1}{z^\alpha-1}.
\]
At \(z=1\), both equal
\((\alpha-1)/\alpha\) by continuity.

For \(i=1,2\), define
\[
 \phi_i^+(z)
 :=\frac{x\,\delta_{a_i-1}(x,y)}{\delta_{a_i}(x,y)}
 =z\,\frac{z^{a_i-1}-1}{z^{a_i}-1},
 \qquad
 \phi_i^-(z)
 :=\frac{y\,\delta_{a_i-1}(x,y)}{\delta_{a_i}(x,y)}
 =\frac{z^{a_i-1}-1}{z^{a_i}-1}.
\]
For $i=3$, define
\[
 \phi_3^+(z)
 :=\frac{y^{r-1}}{\delta_r(x,y)}
 =\frac{z-1}{z^r-1},
 \qquad
 \phi_3^-(z)
 :=\frac{x^{r-1}}{\delta_r(x,y)}
 =z^{r-1}\frac{z-1}{z^r-1}.
\]
Thus \[
1-\phi_3^+(z)
=\frac{x\delta_{r-1}(x,y)}{\delta_r(x,y)},\qquad 1-\phi_3^-(z)
=\frac{y\delta_{r-1}(x,y)}{\delta_r(x,y)}.
\]

To write the preceding sums in terms of \(h_\alpha^A\), recall that
for \(A=\sum_j\lambda_jP_j\),
\[
 f(L_AR_A^{-1})H
 =\sum_{j,k}f\!\left(\frac{\lambda_j}{\lambda_k}\right)P_jHP_k.
\]
Hence, by \eqref{eq:power-forms},
\[
 h_\alpha^A\!\left(f(L_AR_A^{-1})H\right)
 =\sum_{j,k}\delta_{\alpha-1}(\lambda_j,\lambda_k)
 \left|f\!\left(\frac{\lambda_j}{\lambda_k}\right)\right|^2
 \|P_jHP_k\|_2^2.
\]
Applying the preceding calculus to \eqref{sch-ineq}, we get 
\[
 -\Delta'(H)
 +h_r^{A_3}\!\left(
   \bigl[I-\phi_3^\pm(L_{A_3}R_{A_3}^{-1})\bigr]^{-1/2}G_H
 \right)
 \le
 \sum_{i=1}^2 h_{a_i}^{A_i}\!\left(
   \bigl[\phi_i^\pm(L_{A_i}R_{A_i}^{-1})\bigr]^{-1/2}H_i
 \right).
\]
This further yields the lower estimate on $m(H)$:
\[
\begin{aligned}
 2m(H)\geq&
 h_r^{A_3}\!\left(
   \bigl[I-\phi_3^\pm(L_{A_3}R_{A_3}^{-1})\bigr]^{-1/2}G_H
 \right)
 -h_r^{A_3}(G_H)\\
 &\hspace{10mm}-\sum_{i=1}^2\left[
 h_{a_i}^{A_i}\!\left(
   \bigl[\phi_i^\pm(L_{A_i}R_{A_i}^{-1})\bigr]^{-1/2}H_i
 \right)
 -h_{a_i}^{A_i}(H_i)\right]\\
=&
 h_r^{A_3}\!\left(
   \left[
     \frac{\phi_3^\pm(L_{A_3}R_{A_3}^{-1})}
          {I-\phi_3^\pm(L_{A_3}R_{A_3}^{-1})}
   \right]^{1/2}G_H
 \right)\\
 &\hspace{10mm}-\sum_{i=1}^2 h_{a_i}^{A_i}\!\left(
   \left[
     \phi_i^\pm(L_{A_i}R_{A_i}^{-1})^{-1}-I
   \right]^{1/2}H_i
 \right).
\end{aligned}
\]

After averaging these two esimates, we can get the following result, which is enough to prove the positivity of $\Delta(\,\cdot\,)$.
\begin{proposition}\label{lem:one-mean}
There are continuous functions $\phi_i:[0,\infty]\to(0,1)$ such that
\[
 \phi_i(1)=\lambda_i,\qquad
 \phi_i(z)>\lambda_i\quad(z\ne1),
\]
and, for all $H=(H_1,H_2)$,
\begin{equation}\label{eq:one-mean-bound}
 \sum_{i=1}^2 h_{a_i}^{A_i}\bigl((\phi_i(L_{A_i}R_{A_i}^{-1})^{-1}-1)^{1/2}H_i\bigr)+2m(H)
 \ge h_{a_3}^{A_3}
 \left(\left(\frac{\phi_3(L_{A_3}R_{A_3}^{-1})}{1-\phi_3(L_{A_3}R_{A_3}^{-1})}\right)^{1/2}G_H\right) .
\end{equation}
\end{proposition}
\noindent The proof is included in Appendix~\ref{appendix}. Such estimate is enough to give the positvity of $\Delta(\,\cdot\,)$.

\begin{lemma}\label{delta-pos}
Fix $t>0$. For all sufficiently small $s>0$, 
\begin{equation*}
 \Delta(H)\geq0 .
\end{equation*}
Moreover, $\Delta(H)=0$ if and only if $H=0$.
\end{lemma}

\begin{proof}
For $z>0$, put
\[
 k_i(z)=z^{1-a_i/2}\delta_{a_i-1}(z,1)\quad (i=1,2),
 \quad
 k_3(z)=\frac{1}{z^{1-r/2}\delta_{r-1}(z,1)},\quad R_i(s)=\frac{e^{u_i/2}-e^{-u_i/2}}
{e^{v_i/2}-e^{-v_i/2}}
\]
For $i=1,2,3$, define
\[
 \psi_i(z,s)=R_i(s)
              \frac{k_i(e^{-\gamma_i}z)}{k_i(z)}.
\]
 For $i=1,2$,
\[
\frac1{\tau_i^2}
\frac{\delta_{a_i-1}(e^{-\gamma_i}z,1)}
{\delta_{a_i-1}(z,1)}=
\frac1{\tau_i^2}e^{-(a_i-2)\gamma_i/2}
\frac{k_i(e^{-\gamma_i}z)}{k_i(z)}=
R_i(s)\,
\frac{k_i(e^{-\gamma_i}z)}{k_i(z)}
=\psi_i(z,s)
\]
and
\[
\tau_3^2
\frac{\delta_{r-1}(e^{-\gamma_3}z,1)}
{\delta_{r-1}(z,1)}=
\tau_3^2e^{-(r-2)\gamma_3/2}
\frac{k_3(z)}{k_3(e^{-\gamma_3}z)}=
R_3(s)\,
\frac{k_3(z)}{k_3(e^{-\gamma_3}z)}
=\psi_3(z,s)^{-1}.
\]
Hence the definition of $E_{\alpha,z}^{A}$ \eqref{eq:power-forms} gives
\[
 \Delta(H)=\sum_{i=1}^2 h_{a_i}^{A_i}\bigl(\psi_i(L_{A_i}R_{A_i}^{-1},s)^{1/2}H_i\bigr)
 +2m(H)-h_{a_3}^{A_3}
        \bigl(\psi_3(L_{A_3}R_{A_3}^{-1},s)^{-1/2}G_H\bigr) .
\]

We next prove
\begin{equation}\label{eq:strict-scalar-comparison}
 \frac{1}{1+\psi_i(z,s)}<\phi_i(z),\qquad z\in[0,\infty].
\end{equation}
At $s=0$, we have
\[\frac{1}{1+\psi_i(z,0)}=\lambda_i.\]
For $z=1$, write
\[
 \frac{e^{u_i/2}-e^{-u_i/2}}{e^{v_i/2}-e^{-v_i/2}}
 =\frac{e^{s w_i/\lambda_i}-e^{-s w_i/\lambda_i}}{2s w_i}
      \sqrt{(s B_i)^2-(s w_i)^2},
\]
where
\[s B_i=\sum_{j\neq i} sw_i \coth (\frac{sw_j}{\lambda_j})=1-\lambda_i+2ts+O(s^2).\]
Differentiating
\(
\psi_i(z,s)
\)
with respect to $s$ at $z=1$ gives
\[
\partial_s\psi_i(1,s)
=R_i'(s)\frac{k_i(e^{-\gamma_i})}{k_i(1)}
-R_i(s)\gamma_i'(s)\frac{k_i'(e^{-\gamma_i})}{k_i(1)}.
\]
Since $k_i(z)=k_i(z^{-1})$,
we have $k_i'(1)=0$. Hence
\[
\partial_s\psi_i(1,0)=R_i'(0)
-R_i(0)\gamma_i'(0)\frac{k_i'(1)}{k_i(1)}
=\frac{2t}{\lambda_i}> 0.
\]
By continuity, there exist $\varepsilon\in(0,1)$ and $s_0>0$ such that
\[
\psi_i(z,s)>\frac{1-\lambda_i}{\lambda_i},
\qquad z\in I_\varepsilon:=(1-\varepsilon,1+\varepsilon),\quad 0<s<s_0,
\]
which proves \eqref{eq:strict-scalar-comparison} on $I_\varepsilon$.

For $z\in[0,+\infty]/I_\varepsilon$, Propositions~\ref{lem:one-mean} gives $\phi_i(z)\geq \lambda_i+\delta$ for some $\delta>0$. Since
\[
\sup_{u>0}\left|\frac{u k_i'(u)}{k_i(u)}\right|<\infty.
\]
Then
\[
\left|\log \frac{k_i(e^{-\gamma_i}z)}{k_i(z)}\right|=\left|\int_{e^{-\gamma_i}z}^{z}
\frac{k_i'(u)}{k_i(u)}\,du\right|\leq\int_{e^{-\gamma_i}z}^{z}
\frac1u\left|\frac{u k_i'(u)}{k_i(u)}\right|du
<\infty.
\]
Consequently, if $s\to 0^+$, then $\gamma_i\to0$ and
\[
\sup_{z>0}\left|\frac{k_i(e^{-\gamma_i}z)}{k_i(z)}-1\right|
\longrightarrow 0
\]
We then obtain
\[
\begin{aligned}
|\psi_i(z,s)-\frac{1-\lambda_i}{\lambda_i}|
&=\left|R_i(s)\frac{k_i(e^{-\gamma_i}z)}{k_i(z)}-\frac{1-\lambda_i}{\lambda_i}\right|\\
&\leq \frac{k_i(e^{-\gamma_i}z)}{k_i(z)}\left|R_i(s)-\frac{1-\lambda_i}{\lambda_i}\right|
+\frac{1-\lambda_i}{\lambda_i}\left|\frac{k_i(e^{-\gamma_i}z)}{k_i(z)}-1\right|.\end{aligned}
\]
Both terms on the right tend to $0$ uniformly in $z$. Hence
\[
\sup_{z>0}\left|\psi_i(z,s)-\frac{1-\lambda_i}{\lambda_i}\right|\longrightarrow0.
\]
Then there exists $s_1\in(0,s_0)$ such that
\[
\left|\frac1{1+\psi_i(z,s)}-\lambda_i\right|
<\frac{\delta}{2},
\qquad z\in [0,+\infty]/I_\varepsilon,\quad 0<s<s_1.
\]
Consequently,
\[
\phi_i(z)-\frac1{1+\psi_i(z,s)}
>\delta-\frac{\delta}{2}
=\frac{\delta}{2}>0,
\qquad z\in [0,+\infty]/I_\varepsilon,\quad 0<s<s_1.
\]
This proves \eqref{eq:strict-scalar-comparison} everywhere. It follows that \[\psi_i(L_{A_i}R_{A_i}^{-1},s)>\phi_i(L_{A_i}R_{A_i}^{-1})^{-1}-1,\qquad \psi_3(L_{A_3}R_{A_3}^{-1},s)^{-1}<\phi_3(L_{A_3}R_{A_3}^{-1})/(1-\phi_3(L_{A_3}R_{A_3}^{-1})).\] 
 Hence \eqref{eq:one-mean-bound} gives
\[
 \Delta(H)\ge
 \sum_{i=1}^2
 h_{a_i}^{A_i}\bigl((1+\psi_i(L_{A_i}R_{A_i}^{-1},s)-\phi_i(L_{A_i}R_{A_i}^{-1})^{-1})^{1/2}H_i\bigr)>0
 \qquad(H\ne0).
\]
This completes the proof.
\end{proof}

\subsection{Conclusion}
\begin{theorem}\label{thm:thermal-maximizer}
Fix $t>0$. For all sufficiently small $s$, $\|\Phi_{t,s}(A_1,A_2)\|_r=M_{t,s}$ if and only if
\[
 A_i=(1-e^{-a_i\gamma_i})^{m/a_i}e^{-\gamma_i\hat{N}},\qquad i=1,2.
\]
\end{theorem}

\begin{proof}
For one mode, Lemma~\ref{prop:thermal-ward} gives $\Delta(F)=0$, and Lemma
\ref{delta-pos} gives $F_1=F_2=0$. Hence
\[
 \hat{a}A_i=e^{-\gamma_i}A_i\hat{a}\qquad(i=1,2).
\]
Repeat the arguments to each mode, we get that $A_i$ is a thermal state. By Proposition~\ref{prop:regularized-maximizer} and the discussion after that, these thermal states are uniquely decided by the parameters in \eqref{eq:thermal-parameters}. 
\end{proof}

\section{The sharp constant}\label{sec:sharp-constant}

\begin{proof}[Proof of Theorem~\ref{thm:beam-main}]
For $r<\infty$ and fixed $t>0$, Theorem~\ref{thm:thermal-maximizer}
gives $M_{t,s}=M_{t,s}^{\mathrm{th}}$ for all sufficiently small $s$.

When \(s\to 0^+\), we have \(sB_i\to1-\lambda_i\). Hence
\[v_i\sim 2w_i/B_i\sim u_i\lambda_i/(1-\lambda_i).\]
Since \(a_i\gamma_i=u_i+v_i\) and \(\sum_i\lambda_i=1\), it follows that
\[
 1-e^{-a_i\gamma_i}\sim\frac{u_i}{1-\lambda_i},\qquad 1-e^{-u_i}\sim u_i,
 \qquad \sum_i w_i\coth(u_i/2)+2t\sim s^{-1}.
\]
Using $u_i=2s w_i/\lambda_i$ and $\sum_i\lambda_i=1$, substitution
in \eqref{eq:thermal-value} gives
\[
 \lim_{s\to 0^+}M_{t,s}^{1/m}
 =\prod_i\frac{(\lambda_i/w_i)^{\lambda_i}}{(1-\lambda_i)^{1-\lambda_i}}
 =\eta^{-1/p'}(1-\eta)^{-1/q'}\frac{C_pC_q}{C_r}.
\]
By \eqref{eq:regularized-limits} in Proposition~\ref{prop:regularized-maximizer},
\[
 M=\lim_{t\to 0^+}M_t=\lim_{t\to 0^+}\lim_{s\to 0^+}M_{t,s}=\left[\eta^{-1/p'}(1-\eta)^{-1/q'}\frac{C_pC_q}{C_r}\right]^m.
\]

If $r=\infty$, then $q=p'$ and
$\left[\eta^{-1/p'}(1-\eta)^{-1/q'}\frac{C_pC_q}{C_r}\right]^m=\eta^{-m/q}(1-\eta)^{-m/p}$.  We just need to verify that this constant is achievable. For $\varepsilon>0$, take the norm-one inputs. For $\varepsilon>0$, take
\[
 \gamma_1=\frac{\varepsilon}{p(1-\eta)},\qquad
 \gamma_2=\frac{\varepsilon}{q\eta}\]
and set\[
 A_1=(1-e^{-p\gamma_1})^{m/p}e^{-\gamma_1\hat{N}},\qquad
 A_2=(1-e^{-q\gamma_2})^{m/q}e^{-\gamma_2\hat{N}}.
\]
One can verify that, as $\varepsilon\to 0^+$,
\[
\begin{aligned}
 \|B_\eta(A_1,A_2)\|_\infty
 &=\left[
 \frac{(1-e^{-p\gamma_1})^{1/p}(1-e^{-q\gamma_2})^{1/q}}
 {1-(1-\eta)e^{-\gamma_1}-\eta e^{-\gamma_2}}
 \right]^m\\
 &\longrightarrow\eta^{-m/q}(1-\eta)^{-m/p}
 =\left[\eta^{-1/p'}(1-\eta)^{-1/q'}\frac{C_pC_q}{C_r}\right]^m.
\end{aligned}
\]
\end{proof}

\medskip

\noindent{\bf Acknowledgement.} The authors are supported by the National Natural Science Foundation of China (Nos. 12371138 and W2441002). They also would like to thank Professor Ke Li for many helpful discussions.

\medskip

\appendix

\section{Proof of Proposition~\ref{prop:thermal-identities}}\label{app:thermal-identities}

Since $[\hat{a},\cdot]$ is actually the derivative, we have
\[
 \Phi_t([\hat{a},X],Y)
   =\sqrt{w_1}[\hat{a},\Phi_t(X,Y)],
 \qquad
 \Phi_t(X,[\hat{a},Y])
   =\sqrt{w_2}[\hat{a},\Phi_t(X,Y)].
\]
Besides, we have
\[
[\hat{N},\hat{a}]
=[\hat{a}^{\dagger}\hat{a},\hat{a}]
=\hat{a}^{\dagger}[\hat{a},\hat{a}]+[\hat{a}^{\dagger},\hat{a}]\hat{a}
=-\hat{a}.
\]
Hence
\begin{equation}\label{eq:comu}
[\hat{a},e^{-k\hat{N}}]=-(1-e^{-k})e^{-k\hat{N}}\hat{a},\qquad [\hat{a}^{\dagger},e^{-k\hat{N}}]=(1-e^{-k})\hat{a}^{\dagger}e^{-k\hat{N}}.
\end{equation}
This gives
\begin{align*}
[\hat{a},S_iA_i^{\mathrm{th}}S_i]
&=-(1-e^{-u_i})(S_iA_i^{\mathrm{th}}S_i)\hat{a},\\
[\hat{a},\Phi_t(S_1A_1^{\mathrm{th}}S_1,S_2A_2^{\mathrm{th}}S_2)]
&=-(1-e^{-v_3})\Phi_t(S_1A_1^{\mathrm{th}}S_1,S_2A_2^{\mathrm{th}}S_2)\hat{a}.
\end{align*}
Replacing this into the derivative-convolution identity  gives
\[
 \begin{aligned}
 (1-e^{-u_1})
 \Phi_t((S_1A_1^{\mathrm{th}}S_1)\hat{a},S_2A_2^{\mathrm{th}}S_2)
 &=
 \sqrt{w_1}(1-e^{-v_3})
 \Phi_t(S_1A_1^{\mathrm{th}}S_1,S_2A_2^{\mathrm{th}}S_2)\hat{a},\\
 (1-e^{-u_2})
 \Phi_t(S_1A_1^{\mathrm{th}}S_1,(S_2A_2^{\mathrm{th}}S_2)\hat{a})
 &=
 \sqrt{w_2}(1-e^{-v_3})
 \Phi_t(S_1A_1^{\mathrm{th}}S_1,S_2A_2^{\mathrm{th}}S_2)\hat{a}.
 \end{aligned}
\]
At last, $\hat{a}S_i=e^{-\beta_i/2}S_i\hat{a}$ gives
\[
 (M_{t,s}^{\mathrm{th}})^{-1}\Phi_{t,s}(A_1^{\mathrm{th}}\hat{a},A_2^{\mathrm{th}})
 =(M_{t,s}^{\mathrm{th}})^{-1}S_3\Phi_t(S_1A_1^{\mathrm{th}}\hat{a}S_1,S_2A_2^{\mathrm{th}}S_2)S_3=
 e^{-\frac{\beta_1+\beta_3}{2}}\sqrt{w_1}\,
 \frac{1-e^{-v_3}}{1-e^{-u_1}}\,A_3^{\mathrm{th}}\hat{a}.\]
Similarly,
 \[
 (M_{t,s}^{\mathrm{th}})^{-1}\Phi_{t,s}(A_1^{\mathrm{th}},A_2^{\mathrm{th}}\hat{a})
 =
 e^{-\frac{\beta_2+\beta_3}{2}}\sqrt{w_2}\,
 \frac{1-e^{-v_3}}{1-e^{-u_2}}\,A_3^{\mathrm{th}}\hat{a}
\]
We can rewrite
\begin{equation*}
 \begin{aligned}
 (M_{t,s}^{\mathrm{th}})^{-1}\Phi_{t,s}(A_1^{\mathrm{th}}\hat{a},A_2^{\mathrm{th}})
 &=\tau_3\sqrt{1-e^{-a_3\gamma_3}}\,d_1A_3^{\mathrm{th}}\hat{a},\\
 (M_{t,s}^{\mathrm{th}})^{-1}\Phi_{t,s}(A_1^{\mathrm{th}},A_2^{\mathrm{th}}\hat{a})
 &=\tau_3\sqrt{1-e^{-a_3\gamma_3}}\,d_2A_3^{\mathrm{th}}\hat{a}.
 \end{aligned}
\end{equation*}
This proves \eqref{thermal-id}.

Moreover, \eqref{eq:comu} gives
\[
 \Phi_t(S_1A_1^{\mathrm{th}}S_1\hat{a},\hat{a}^{\dagger}S_2A_2^{\mathrm{th}}S_2)
 =
 -\frac{\sqrt{w_1w_2}}
 {(1-e^{-u_1})(1-e^{-u_2})}[\hat{a},[\hat{a}^{\dagger},\Phi_t(S_1A_1^{\mathrm{th}}S_1,S_2A_2^{\mathrm{th}}S_2)]].
\]
It also yields
\[
 [\hat{a},[\hat{a}^{\dagger},e^{-k\hat{N}}]]
 =(1-e^{-k})\bigl(\hat{a}\hat{a}^{\dagger}-e^k \hat{a}^{\dagger}\hat{a}\bigr)e^{-k\hat{N}}.
\]
Hence
\[
\begin{aligned}
 &\frac{\Tr\!\left(S_3(A_3^{\mathrm{th}})^{r-1}S_3\cdot[\hat{a},[\hat{a}^{\dagger},\Phi_t(S_1A_1^{\mathrm{th}}S_1,S_2A_2^{\mathrm{th}}S_2)]]\right)}{\Tr(S_3(A_3^{\mathrm{th}})^{r-1}S_3\cdot\Phi_t(S_1A_1^{\mathrm{th}}S_1,S_2A_2^{\mathrm{th}}S_2))}\\
=&\frac{\Tr\!\left[
 [S_3(A_3^{\mathrm{th}})^{r-1}S_3,\hat{a}][\hat{a}^{\dagger}
 \Phi_t(S_1A_1^{\mathrm{th}}S_1,S_2A_2^{\mathrm{th}}S_2)]
 \right]}
 {\Tr\!\left[
 S_3(A_3^{\mathrm{th}})^{r-1}S_3
 \Phi_t(S_1A_1^{\mathrm{th}}S_1,S_2A_2^{\mathrm{th}}S_2)
 \right]}\\
 =&\frac{\Tr\!\left[
 S_3(A_3^{\mathrm{th}})^{r-1}S_3\,\hat{a}\hat{a}^{\dagger}\,
 \Phi_t(S_1A_1^{\mathrm{th}}S_1,S_2A_2^{\mathrm{th}}S_2)
 \right]}
 {\Tr\!\left[
 S_3(A_3^{\mathrm{th}})^{r-1}S_3
 \Phi_t(S_1A_1^{\mathrm{th}}S_1,S_2A_2^{\mathrm{th}}S_2)
 \right]}\\
=&\frac{(1-e^{-u_3})(1-e^{-v_3})}{1-e^{-a_3\gamma_3}}.
\end{aligned}
\]
Using traciality, this yields
\begin{equation*}
 \begin{aligned}
 &(M_{t,s}^{\mathrm{th}})^{-1}
 \Tr (A_3^{\mathrm{th}})^{r-1}\Phi_{t,s}(A_1^{\mathrm{th}}\hat{a},\hat{a}^{\dagger}A_2^{\mathrm{th}})\\
 &\quad=-e^{-\frac{\beta_1+\beta_2}{2}}
 \frac{\sqrt{w_1w_2}}
 {(1-e^{-u_1})(1-e^{-u_2})}
 \frac{(1-e^{-u_3})(1-e^{-v_3})}
      {1-e^{-a_3\gamma_3}}
 =-d_1d_2.
 \end{aligned}
\end{equation*}
This proves \eqref{id3}.

\section{Proof of Proposition~\ref{lem:one-mean}}\label{appendix}
For $i=1,2$, we first work on the unit spheres of $\s_{a_i}$  that \(\|A_i\|_{a_i}=1\). For any possible perturbation $H_i$ 
\[
0=\left.\frac{d}{d\varepsilon}\right|_{\varepsilon=0}
\operatorname{Tr}\bigl[(A_i+\varepsilon H_i)^{a_i}\bigr]
=a_i\operatorname{Tr}(A_i^{a_i-1}H_i),\qquad i=1,2.
\]
Thus 
\[
\Tr(A_i^{a_i-1}H_i)=0,\qquad \Tr(A_3G_H)=0.
\]
We call these perturbation centered. 
Let \(\mathcal H_i\)
be the completion all centered $H_i$ (or $G_H$) at \(A_i\)
in the norm \((h_{a_i}^{A_i}(\cdot))^{1/2}\). One can check that
\(G_H\in\mathcal H_3\) for \(H\in\mathcal H_1\oplus\mathcal H_2\).

 Since \(-\Delta'\) extends to a bounded nonnegative
quadratic form on \(\mathcal H_1\oplus\mathcal H_2\), we denote its Riesz representation by
\[
-\Delta'(H)
=\langle H,\mathcal{R}_\Delta H\rangle_{\mathcal H_1\oplus\mathcal H_2}
=\|\mathcal{R}_\Delta^{1/2}H\|_{\mathcal H_1\oplus\mathcal H_2}^2.
\] 
Define \(V_1,V_2,V_3\) on \(\mathcal H_1,\mathcal H_2,\mathcal H_3\),
respectively, with values in
\((\mathcal H_1\oplus\mathcal H_2)\oplus\mathcal H_3\), by
\begin{align*}
V_1H_1 &= \bigl(\mathcal{R}_\Delta^{1/2}(H_1,0),\,G(H_1,0)\bigr),\quad V_2H_2= \bigl(\mathcal{R}_\Delta^{1/2}(0,H_2),\,G(0,H_2)\bigr)
\end{align*}
and $V_3Y=(0,Y)$ for $Y\in\mathcal H_3$. For \(H=(H_1,H_2)\), linearity gives
\[
V_1H_1+V_2H_2=(\mathcal{R}_\Delta^{1/2}H,\,GH).
\]
The map \(V_3\) is an isometry for the direct-sum norm. The proof
below verifies that \(V_1\) and \(V_2\) are also isometries.

\begin{proposition}\label{lem:ordered-covariances}
With the notation above,
\begin{equation}\label{eq:input-columns}
 \sum_{i=1}^3
 V_i\phi_i^+(L_{A_i}R_{A_i}^{-1})V_i^*\le I,
 \qquad
 \sum_{i=1}^3
 V_i\phi_i^-(L_{A_i}R_{A_i}^{-1})V_i^*\le I.
\end{equation}
\end{proposition}

\begin{proof}
To verify that \(V_i\) is an isometry for \(i=1,2\), take
\(H=(H_1,0)\) if \(i=1\) and \(H=(0,H_2)\) if \(i=2\).
In either case, \(m(H)\) vanishes. The definition of \(\Delta'\) gives
\[
-\Delta'(H)+\|GH\|_{\mathcal H_3}^2=h_{a_i}^{A_i}(H_i).
\]
By the definitions of \(V_i\) and \(\mathcal{R}_\Delta\), the direct-sum norm satisfies
\[
\|V_iH_i\|^2
=\|\mathcal{R}_\Delta^{1/2}H\|_{\mathcal H_1\oplus\mathcal H_2}^2
  +\|GH\|_{\mathcal H_3}^2
=-\Delta'(H)+\|GH\|_{\mathcal H_3}^2
=h_{a_i}^{A_i}(H_i).
\]
Thus \(V_1\) and \(V_2\) are isometries. For \(V_3\), the identity
\(V_3Y=(0,Y)\) gives \(\|V_3Y\|^2=\|Y\|_{\mathcal H_3}^2\).
The inequality obtained above reads
\[
-\Delta'(H)
+\left\|
\bigl(I-\phi_3^\pm(L_{A_3}R_{A_3}^{-1})\bigr)^{-1/2}GH
\right\|_{\mathcal H_3}^2
\le
\sum_{i=1}^2
\left\|
\phi_i^\pm(L_{A_i}R_{A_i}^{-1})^{-1/2}H_i
\right\|_{\mathcal H_i}^2.
\]
On the finite spectral core, use
\[
\widetilde H=
\left(
\phi_1^\pm(L_{A_1}R_{A_1}^{-1})^{1/2}H_1,\,
\phi_2^\pm(L_{A_2}R_{A_2}^{-1})^{1/2}H_2
\right).
\]
On the left, use
\[
-\Delta'(\widetilde H)
=\|\mathcal{R}_\Delta^{1/2}\widetilde H\|^2
,\qquad
V_1\widetilde H_1+V_2\widetilde H_2
=(\mathcal{R}_\Delta^{1/2}\widetilde H,G\widetilde H).
\]
This gives
\[
\left\|
\begin{pmatrix}
I & 0\\
0 & \bigl(I-\phi_3^\pm(L_{A_3}R_{A_3}^{-1})\bigr)^{-1/2}
\end{pmatrix}
\sum_{i=1}^2
V_i\phi_i^\pm(L_{A_i}R_{A_i}^{-1})^{1/2}H_i
\right\|^2
\le
\sum_{i=1}^2\|H_i\|_{\mathcal H_i}^2.
\]
The linear map inside the norm therefore extends by density to a
contraction on \(\mathcal H_1\oplus\mathcal H_2\).

We now compute its adjoint. Let
\(X\in\mathcal H_1\oplus\mathcal H_2\) and
\(Y\in\mathcal H_3\). Initially, take \(H_1,H_2\) and \(Y\) with
finite spectral support. Then
\[
\begin{aligned}
&\left\langle
\begin{pmatrix}
I&0\\
0&\bigl(I-\phi_3^\pm(L_{A_3}R_{A_3}^{-1})\bigr)^{-1/2}
\end{pmatrix}
\sum_{i=1}^2
V_i\phi_i^\pm(L_{A_i}R_{A_i}^{-1})^{1/2}H_i,\,
\bigl(X,(I-\phi_3^\pm(L_{A_3}R_{A_3}^{-1}))^{1/2}Y\bigr)
\right\rangle\\
&\qquad=
\left\langle
\sum_{i=1}^2
V_i\phi_i^\pm(L_{A_i}R_{A_i}^{-1})^{1/2}H_i,\,
(X,Y)
\right\rangle\\
&\qquad=
\sum_{i=1}^2
\left\langle
H_i,\,
\phi_i^\pm(L_{A_i}R_{A_i}^{-1})^{1/2}V_i^*(X,Y)
\right\rangle.
\end{aligned}
\]
Hence, by the definition of the adjoint, its value at
\[
\bigl(X,(I-\phi_3^\pm(L_{A_3}R_{A_3}^{-1}))^{1/2}Y\bigr)
\]
is
\[
\left(
\phi_1^\pm(L_{A_1}R_{A_1}^{-1})^{1/2}V_1^*(X,Y),\,
\phi_2^\pm(L_{A_2}R_{A_2}^{-1})^{1/2}V_2^*(X,Y)
\right).
\]
Since the adjoint of a contraction is again a contraction, it follows that
\[
\begin{aligned}
&\sum_{i=1}^2
\left\|
\phi_i^\pm(L_{A_i}R_{A_i}^{-1})^{1/2}V_i^*(X,Y)
\right\|_{\mathcal H_i}^2\\
&\qquad\leq
\|X\|^2+
\left\|
\bigl(I-\phi_3^\pm(L_{A_3}R_{A_3}^{-1})\bigr)^{1/2}Y
\right\|_{\mathcal H_3}^2\\
&\qquad=
\|X\|^2+\|Y\|^2
-\left\|
\phi_3^\pm(L_{A_3}R_{A_3}^{-1})^{1/2}Y
\right\|_{\mathcal H_3}^2.
\end{aligned}
\]
Since \(V_3Y=(0,Y)\), we have \(V_3^*(X,Y)=Y\). Therefore,
\[
\sum_{i=1}^3
\left\|
\phi_i^\pm(L_{A_i}R_{A_i}^{-1})^{1/2}V_i^*(X,Y)
\right\|_{\mathcal H_i}^2
\leq\|(X,Y)\|^2.
\]
The identity and the inequality extend from finite spectral support by
density. Since \((X,Y)\) is arbitrary, we prove that
\[
\sum_{i=1}^3
V_i\phi_i^\pm(L_{A_i}R_{A_i}^{-1})V_i^*
\leq I,
\]
which is \eqref{eq:input-columns}.
\end{proof}

\begin{proof}[Proof of Proposition~\ref{lem:one-mean}]
Fix $i$. We first determine a scalar mean $M$ for which (when $z=1$, $\phi_i^\pm(1)=\lambda_i$)
\[
 M(\phi_i^+(z),\phi_i^-(z))=\lambda_i
 \qquad(0<z<\infty).
\]
Write $M(x,y)=x f(y/x)$. Substituting the formulas for $\phi_i^\pm(z)$ gives
\[
\begin{aligned}
 f(z^{-1}) &= \frac{\lambda_i}{\phi_i^+(z)}
 = \lambda_i\frac{z^{-a_i}-1}{z^{1-a_i}-1},\,\, i\neq 3,\qquad f(z^{r-1}) &= \frac{\lambda_3}{\phi_3^+(z)}
 = \lambda_3\frac{z^r-1}{z-1},\,\, i=3.
\end{aligned}
\]
This gives the family
\[
 M_\lambda(x,y)=x f_\lambda(y/x),\qquad
 f_\lambda(z)=\lambda\frac{z^{j+1}-1}{z^j-1},
 \qquad j=\frac{\lambda}{1-\lambda},
\]
with $f_\lambda(1)=1$ by continuity. For $0<\lambda\le1/2$, this defines a
symmetric Kubo--Ando mean \cite{KuboAndo}. Indeed, $f_\lambda(1)=1$,
$zf_\lambda(z^{-1})=f_\lambda(z)$, and
\[
f_\lambda(z)
=\lambda\left(z+\left(j\int_0^1(1-u+uz)^{j-1}\,du\right)^{-1}\right)
\]
is operator monotone. For $0<x<y$,
\[
 M_\lambda(x,y)=\frac{\int_x^y u^j\,du}{\int_x^y u^{j-1}\,du}
\]
is strictly increasing in $\lambda$.

Choose $i_0$ with $\lambda_{i_0}=\max_i\lambda_i$. The identity
$\sum_i\lambda_i=1$ gives
\[
 \max_{i\ne i_0}\lambda_i<C<\min\left\{\frac12,1-\lambda_{i_0}\right\}
\]
for some $C$. Put
\[
 \phi_i=M_C(\phi_i^+,\phi_i^-)\quad(i\ne h),\qquad
 \phi_h=1-M_C(1-\phi_h^+,1-\phi_h^-).
\]
Recall that \eqref{eq:input-columns} gives
\[
\sum_{i\ne h}
V_i\phi_i^\pm(L_{A_i}R_{A_i}^{-1})V_i^*
\le
I-V_h\phi_h^\pm(L_{A_h}R_{A_h}^{-1})V_h^*.
\] Since
each $V_i$ is an isometry, superadditivity and monotonicity of
$M_C$ give \cite{KuboAndo}
\[
 \begin{aligned}
 \sum_{i\ne {i_0}}V_i\phi_i(L_{A_i}R_{A_i}^{-1})V_i^*
 &\le M_\theta\bigl(I-V_{i_0}\phi_{i_0}^+(L_{A_{i_0}}R_{A_{i_0}}^{-1})V_{i_0}^*,\,
                    I-V_{i_0}\phi_{i_0}^-(L_{A_{i_0}}R_{A_{i_0}}^{-1})V_{i_0}^*\bigr)\\
 &=I-V_{i_0}\phi_{i_0}(L_{A_{i_0}}R_{A_{i_0}}^{-1})V_{i_0}^*.
 \end{aligned}
\]
Similarly,
\[
 \sum_{i\ne i_0}V_i^*\phi_i(L_{A_i}R_{A_i}^{-1})V_i
 \leq I-V_{i_0}^*\phi_{i_0}(L_{A_{i_0}}R_{A_{i_0}}^{-1})V_{i_0}.
\]
Substituting for $-\Delta^\prime(H)$
proves the assertion.

The scalar identities
\[
 M_{\lambda_i}(\phi_i^+,\phi_i^-)=\lambda_i,\qquad
 M_{1-\lambda_i}(1-\phi_i^+,1-\phi_i^-)=1-\lambda_i
\]
follow from the formula for $f_\lambda$ and the identity
\[
 \frac{1-\phi_i^-(z)}{1-\phi_i^+(z)}
 =\left(\frac{\phi_i^+(z)}{\phi_i^-(z)}\right)^{\lambda_i/(1-\lambda_i)} .
\]
The choice of $C$ and strict monotonicity give
$\phi_i(z)>\lambda_i$ for $z\ne1$. At $z=1$ there is equality.
As $z\to 0^+$ or $z\to\infty$, the limits are $C$ for
$i\ne i_0$ and $1-C$ for $i=i_0 $.

We finally extend \eqref{eq:one-mean-bound} from centered directions
to all directions of finite form energy. Write
\[
H_i=H_i^\circ+c_iA_i,\qquad
c_i=\Tr(A_i^{a_i-1}H_i),\qquad i=1,2.
\]
Since $\Tr(A_i^{a_i})=1$, each $H_i^\circ$ is centered. Put
$H^\circ=(H_1^\circ,H_2^\circ)$.

Because \(
\bigl(L_{A_i}R_{A_i}^{-1}\bigr)A_i=A_i\),
we have
\[
\bigl(\phi_i(L_{A_i}R_{A_i}^{-1})^{-1}-I\bigr)^{1/2}A_i
=(\lambda_i^{-1}-1)^{1/2}A_i,\qquad i=1,2,
\]
and
\[
\left(
\frac{\phi_3(L_{A_3}R_{A_3}^{-1})}
{I-\phi_3(L_{A_3}R_{A_3}^{-1})}
\right)^{1/2}A_3
=\left(\frac{\lambda_3}{1-\lambda_3}\right)^{1/2}A_3.
\]
For any continuous $f$,
\[
\Tr\!\left(
A_i^{a_i-1}f(L_{A_i}R_{A_i}^{-1})X
\right)
=f(1)\Tr(A_i^{a_i-1}X).
\]

The inner product induced by
$h_{a_i}^{A_i}$ is
\[
h_{a_i}^{A_i}(X,Y)
=\sum_{j,k}
\delta_{a_i-1}(\lambda_{j},\lambda_{k})
\Tr\!\left[(P_{j}XP_{k})^*P_{j}YP_{k}\right].
\]
Thus, 
\[h_{a_i}^{A_i}(H_i)=h_{a_i}^{A_i}(H_i^\circ)+h_{a_i}^{A_i}(c_iA_i)+h_{a_i}^{A_i}(H_i^\circ,c_iA_i).\]
Moreover, it gives
\begin{equation}\label{eq:polarization-with-A}
h_{a_i}^{A_i}(X,A_i)
=(a_i-1)\Tr(A_i^{a_i-1}X^*).
\end{equation}

We now apply these identities with
\(
f(z)=\bigl(\phi_i(z)^{-1}-1\bigr)^{1/2}.
\)
Since $H_i^\circ$ is centered, 
\[\Tr\!\left[
A_i^{a_i-1}
\left(
\bigl(\phi_i(L_{A_i}R_{A_i}^{-1})^{-1}-I\bigr)^{1/2}H_i^\circ
\right)^*
\right]=
\bigl(\lambda_i^{-1}-1\bigr)^{1/2}
\overline{\Tr(A_i^{a_i-1}H_i^\circ)}=0.
\]
By \eqref{eq:polarization-with-A}, this shows that $h_{a_i}^{A_i}(H_i^\circ,c_iA_i)$ vanishes. For $i=3$, it follows that
\[
G_H=G_{H^\circ}+(c_1+c_2)A_3,\qquad
\Tr(A_3^{r-1}G_{H^\circ})=0,
\]
and
\(
h_{r}^{A_3}(G_H^\circ,(c_1+c_2)A_3)\)
vanishes. Moreover, 
\[
\begin{aligned}
m(H)
={}&m(H^\circ)
+\frac{
\Re\!\left(c_2\Tr[\cR_1(H_1^\circ)^*]\right)}
{\|\Phi_{t,s}(A_1,A_2)\|_r}
+\frac{
\Re\!\left(\overline{c_1}\Tr(\cR_2H_2^\circ)\right)}
{\|\Phi_{t,s}(A_1,A_2)\|_r}
+\Re(\overline{c_1}c_2)\\
={}&m(H^\circ)
+\Re\!\left(
c_2\overline{\Tr(A_1^{a_1-1}H_1^\circ)}
\right)
+\Re\!\left(
\overline{c_1}\Tr(A_2^{a_2-1}H_2^\circ)
\right)
+\Re(\overline{c_1}c_2)\\
={}&m(H^\circ)+\Re(\overline{c_1}c_2).
\end{aligned}
\]

For the radial parts, we use
\[
h_{a_i}^{A_i}(A_i)=a_i-1,\qquad h_r^{A_3}(A_3)=r-1
\]
together with
\[
(a_i-1)(\lambda_i^{-1}-1)=1\quad(i=1,2),\qquad
(r-1)\frac{\lambda_3}{1-\lambda_3}=1.
\]
Substituting $H_i=H_i^\circ+c_iA_i$ into
\eqref{eq:one-mean-bound} and using the vanishing of the mixed terms,
we obtain
\[
\begin{aligned}
&\sum_{i=1}^2
h_{a_i}^{A_i}\!\left(
\bigl(\phi_i(L_{A_i}R_{A_i}^{-1})^{-1}-I\bigr)^{1/2}H_i
\right)+2m(H)\\
&=\sum_{i=1}^2
h_{a_i}^{A_i}\!\left(
\bigl(\phi_i(L_{A_i}R_{A_i}^{-1})^{-1}-I\bigr)^{1/2}H_i^\circ
\right)+2m(H^\circ)\\
&\qquad+\sum_{i=1}^2
h_{a_i}^{A_i}\!\left(
\bigl(\phi_i(L_{A_i}R_{A_i}^{-1})^{-1}-I\bigr)^{1/2}c_iA_i
\right)
+2\Re(\overline{c_1}c_2)\\
&=\sum_{i=1}^2
h_{a_i}^{A_i}\!\left(
\bigl(\phi_i(L_{A_i}R_{A_i}^{-1})^{-1}-I\bigr)^{1/2}H_i^\circ
\right)+2m(H^\circ)\\
&\qquad+|c_1|^2+|c_2|^2+2\Re(\overline{c_1}c_2)\\
&\geq
h_r^{A_3}\!\left(
\left(
\frac{\phi_3(L_{A_3}R_{A_3}^{-1})}
{I-\phi_3(L_{A_3}R_{A_3}^{-1})}
\right)^{1/2}G_{H^\circ}
\right)
+|c_1+c_2|^2\\
&=
h_r^{A_3}\!\left(
\left(
\frac{\phi_3(L_{A_3}R_{A_3}^{-1})}
{I-\phi_3(L_{A_3}R_{A_3}^{-1})}
\right)^{1/2}G_{H^\circ}
\right)\\
&\qquad+
h_r^{A_3}\!\left(
\left(
\frac{\phi_3(L_{A_3}R_{A_3}^{-1})}
{I-\phi_3(L_{A_3}R_{A_3}^{-1})}
\right)^{1/2}(c_1+c_2)A_3
\right)\\
&=
h_r^{A_3}\!\left(
\left(
\frac{\phi_3(L_{A_3}R_{A_3}^{-1})}
{I-\phi_3(L_{A_3}R_{A_3}^{-1})}
\right)^{1/2}G_H
\right).
\end{aligned}
\]
Here we finish the proof.
\end{proof}

\bibliographystyle{amsplain}
\bibliography{references}
\end{document}